\pdfoutput=1
\documentclass[sigconf,nonacm,pbalance]{acmart}

\usepackage{array}
\usepackage{multirow}
\usepackage{subcaption}
\usepackage{enumitem}

\theoremstyle{acmplain}

\newtheorem{observation}{Observation}
\newtheorem{property}{Property}

\theoremstyle{acmdefinition}
\newtheorem{definition}{Definition}
\newtheorem{example}{Example}

\newcommand{\spara}[1]{\par\addvspace{\smallskipamount}\noindent\textbf{#1}}

\newcommand{\degk}{deg-$k$-core}
\newcommand{\nbr}{nbr-$k$-core}
\newcommand{\kd}{$(k,d)$-core}
\newcommand{\kq}{$(k,q)$-core}
\newcommand{\ab}{$(\alpha,\beta)$-core}
\newcommand{\kt}{$(k,t)$-hypercore}
\newcommand{\kg}{$(k,g)$-core}
\newcommand{\kgp}{$(k,g,p)$-core}
\newcommand{\ks}{$(k,s)$-core}
\newcommand{\kabts}{$(k,\alpha,\beta)$-truss}
\newcommand{\kkts}{$(k_{in},k_{out})$-truss}
\newcommand{\kts}{Hyper $k$-truss}
\newcommand{\DCS}{\textsf{DCS}}

\begin{document}

\title[Comparative Analysis of Hypergraph Cohesive Models]{Comparative Analysis of Cohesive Subgraph Discovery Models in Hypergraphs: Structural Relations, Trade-offs, and Guidelines}

\author{Seungchan Choi}
\affiliation{%
  \department{Department of Computer Science and Engineering}
  \institution{UNIST}
  \city{Ulsan}
  \country{Republic of Korea}}
\email{unknown@unist.ac.kr}

\author{Dahee Kim}
\affiliation{%
  \department{Department of Computer Science and Engineering}
  \institution{UNIST}
  \city{Ulsan}
  \country{Republic of Korea}}
\email{dahee@unist.ac.kr}

\author{Hyewon Kim}
\affiliation{%
  \institution{GraphAI Co., Ltd.}
  \city{Daejeon}
  \country{Republic of Korea}}
\email{hwkim@graphai.io}

\author{Sehan Kim}
\affiliation{%
  \department{Department of Computer Science and Engineering}
  \institution{UNIST}
  \city{Ulsan}
  \country{Republic of Korea}}
\email{sehan042175@unist.ac.kr}

\author{Junghoon Kim}
\authornote{Corresponding author.}
\affiliation{%
  \department{Department of Computer Science and Engineering}
  \institution{UNIST}
  \city{Ulsan}
  \country{Republic of Korea}}
\email{junghoon.kim@unist.ac.kr}

\begin{abstract}
Hypergraphs naturally represent higher-order interactions involving multiple nodes, motivating diverse cohesive subgraph models based on degree, neighbourhood, fraction, support, interaction strength, and truss-like structures. However, differences in cohesion signals, subhypergraph semantics, parameters, and computational objectives make these models difficult to compare and select in practice. This paper presents a systematic comparative study of eight core-based and three truss-based cohesive subgraph models for hypergraphs, examining their distinct notions of cohesiveness within a unified analytical framework. We organise the models by their structural properties and computation or decomposition capabilities, and establish formal containment, equivalence, and incomparability relations under compatible semantics. We then evaluate them under a common experimental protocol, comparing their scalability, parameter sensitivity, output structure, density, and pairwise cohesiveness. Our results show that computational feasibility, particularly for truss-based models, depends strongly on model-specific auxiliary structures and input characteristics, while different models produce substantially different subhypergraphs and parameter responses. The study provides practical guidance for selecting models according to dataset characteristics, computational constraints, and analytical objectives.
\end{abstract}

\keywords{Cohesive subgraph discovery, Hypergraph mining, Clustering, Core decomposition}

\maketitle

\section{Introduction}
\label{sec:introduction}

In many real-world domains, entities engage in higher-order interactions that involve several participants simultaneously, e.g., teams of collaborators, groups of co-purchased products, or jointly activated biological processes~\cite{battiston2020networks, benson2016higher}.
Traditional graphs model only pairwise relations, failing to capture such multi-way dependencies.
\emph{Hypergraphs} offer a natural representation by allowing each hyperedge to connect an arbitrary number of nodes, thereby preserving the higher-order structure of complex interactions~\cite{zhou2006learning}.
This representation has been widely adopted for modelling systems in diverse domains including social networks~\cite{cho2011friendship}, molecular biology~\cite{feng2021hypergraph}, recommender systems~\cite{ni2019justifying}, machine learning~\cite{feng2019hypergraph}, and legislative co-sponsorship~\cite{Fowler-2006-cosponsorship}.
Although one may project hypergraphs into traditional graphs via pairwise expansion or bipartite transformation \cite{pu2012hypergraph, yoon2020much}, such pairwise expansions may lose higher-order information, whereas bipartite transformations preserve the incidence structure but change the representation on which the analysis is performed.
Analysing data directly as hypergraphs therefore represents higher-order structural relationships more faithfully.

One of the fundamental analytical tasks in graph analysis is the discovery of \emph{cohesive substructures}—densely connected subsets that often correspond to communities, functional modules, or correlated user groups. In graph mining, cohesive patterns have long been characterised by the $k$-core~\cite{seidman1983network, batagelj2003m, malliaros2020core} and $k$-truss~\cite{cohen2008trusses, wang2012truss}, which have motivated various cohesive formulations for hypergraphs. Such structures support numerous applications, including community detection~\cite{fortunato2010community}, anomaly detection~\cite{akoglu2015graph}, and higher-order link prediction \cite{benson2018simplicial}. Cohesive subgraph discovery has consequently received sustained attention across data mining, database, and network science research~\cite{fang2020survey, kim2024experimental}. Kim et al.~\cite{kim2024experimental} conducted a systematic empirical comparison of cohesive subgraph models on conventional graphs. Building upon this comparative perspective, our study investigates cohesive models in hypergraphs, where hyperedges of arbitrary cardinality introduce additional dimensions of cohesiveness, including the treatment of partially retained hyperedges and the preservation of higher-order interactions.

In recent years, a wide range of cohesive subgraph models has been proposed for hypergraphs~\cite{lee2025survey}. These models encode cohesiveness through different structural signals, including node degree~\cite{sun2020fully,lee2023k}, number of neighbours~\cite{nbrkcore}, repeated pairwise co-occurrence~\cite{kgcore}, hyperedge participation constraints~\cite{bu2023hypercore,lee2023k,kim2025beyond}, decay-adjusted interaction strength~\cite{kim2025user}, and triangle- or hyperedge-based support structures~\cite{wang2022efficient,wang2024parallel,qin2025truss}. These formulations differ not only in the structural property used to define cohesiveness, but also in their subhypergraph semantics, parameterisation, and computational requirements. Models with multiple constraints introduce heterogeneous parameter spaces, making outputs and parameter effects hard to compare.

Although many hypergraph cohesive models have been proposed, their practical comparison remains challenging. Existing studies employ different datasets, implementations, parameter settings, and evaluation criteria, making results across studies difficult to compare directly. More fundamentally, the models differ in their structural units, subhypergraph semantics, and parameter meanings, so even identical numerical thresholds do not generally represent comparable levels of cohesiveness across models.

This difficulty is further amplified by the absence of a universal evaluation criterion.
Unlike supervised prediction tasks, cohesive subgraph discovery does not always have a single ground-truth output against which all models can be judged.
A larger output is not necessarily better, a smaller output is not necessarily more informative, and different parameter settings may change both the size and the semantics of the discovered structure.
Therefore, the goal of comparing hypergraph cohesive models should not be to identify a universally best method, but to understand how their structural assumptions translate into different output characteristics, parameter responses, and computational behaviour under common experimental conditions.

To address this issue, we present a comparative empirical study of cohesive subgraph discovery models in hypergraphs.
Our study brings together existing core-based and truss-based cohesive models defined directly on hypergraphs, each supported by a computation or decomposition algorithm in its original paper. By preserving their original definitions and examining them within a unified comparative framework, we provide a systematic understanding of how different notions of cohesiveness relate to one another and translate into distinct structural characteristics and computational behaviour.
Our classification characterises representative models along four complementary dimensions: the structural signal used to define cohesion, the semantics of the returned subhypergraph, the required parameters, and the available computation or decomposition procedures. We then implement and evaluate core-based and truss-based models under a common experimental setting with consistent data processing and predefined parameter configurations.
Our study uses real-world and synthetic datasets covering diverse domains such as collaboration, commerce, mobility, and face-to-face contacts~\cite{Amburg2020categorical, nbrkcore, Benson2018subset, cho2011friendship, chodrow2021hypergraph, ni2019justifying}.
Our analysis focuses on observable model behaviour, including output size, retained hyperedge structure, density, pairwise cohesiveness, parameter sensitivity, and computational scalability.

The contributions of this paper are summarised as follows.
\begin{itemize}[leftmargin=*]
    \item We organise existing hypergraph cohesive models by their structural characteristics and computational objectives.
    \item We establish formal relations among the models, including containment, equivalence, and incomparability.
    \item We evaluate the models under a common experimental setting on synthetic and real-world hypergraphs.
    \item We compare their output behaviour, parameter sensitivity, and computational scalability.
    \item We provide guidelines for model and parameter selection based on dataset characteristics and analytical objectives.
\end{itemize}

Together, these contributions reveal the structural and computational trade-offs among hypergraph cohesive models and provide actionable insights for selecting appropriate models under diverse data characteristics and analytical objectives.

\begin{table}[t]
\small
\centering
\renewcommand{\arraystretch}{1.3}
\caption{Notations}
\label{tab:notations}
\begin{tabular}{c||l}
\hline
\textbf{Notation} & \textbf{Description} \\ \hline \hline
$G$ & a hypergraph \\ \hline
$G_{\mathrm{s}}[V']$ & a node-based strongly-induced subhypergraph \\ \hline
$G_{\mathrm{p}}[V']$ & a node-based partially-induced subhypergraph \\ \hline
$G[E']$ & a hyperedge-induced subhypergraph \\ \hline
$\mathcal{E}(v)$ & the set of hyperedges which contain a node $v$ in $G$ \\ \hline
$|e|$ & the cardinality of hyperedge $e$ in $G$  \\ \hline
$deg(v)$ & the degree of node $v$ in $G$  \\ \hline
$nb(v)$ & the set of neighbours of $v$ in $G$  \\ \hline
$\mathcal{F}(e,V')$ & the fraction of $e$ of node set $V'\subseteq V$ in $G$ \\ \hline
$\mathcal{S}(u,v)$ & the support value of $u$ and $v$ in $E$ \\ \hline
$\mathcal{C}$ & subhypergraph in the core models \\ \hline
$\mathcal{T}$ & subhypergraph in the truss models \\ \hline
$\mathcal{B}$ & the sum of all hyperedge cardinalities \\ \hline
$nb_g(v)$ & the set of $g$-neighbours of $v$\\ \hline
$nb_s(v)$ & the set of $s$-neighbours of $v$\\ \hline
\end{tabular}
\end{table}

\section{Preliminaries}\label{sec:preliminary}

This section introduces the basic terminology and introduces cohesive subgraph models in hypergraphs. Table~\ref{tab:notations} summarises the notations used throughout the paper.

\begin{definition}[\underline{Hypergraph}]
A hypergraph $G=(V,E)$ consists of a set of nodes $V$ and a set of hyperedges $E$. Each hyperedge $e\in E$ is a subset of $V$ and contains at least two nodes since hyperedges containing only one node are trivial.
\end{definition}

Given a hypergraph $G=(V,E)$ and a node $v\in V$, we denote by $\mathcal{E}(v)$ the set of hyperedges that contain $v$. For multiple nodes $v_1, v_2, \cdots v_n\in V$, we define $\mathcal{E}(v_1, v_2, \cdots, v_n)=\mathcal{E}(v_1)\cap\mathcal{E}(v_2)\cap\cdots\cap\mathcal{E}(v_n)$, as the set of hyperedges that contain all of them.
$G_{\mathrm{s}}[V']$ and $G_{\mathrm{p}}[V']$ denote subhypergraphs of $G$ defined by a node set $V'\subseteq V$, and $G[E']$ denotes one defined by a hyperedge set $E'\subseteq E$.

We now present the key concepts of hypergraphs.

\begin{definition}[\underline{Cardinality}]
Given a hypergraph $G=(V,E)$ and a hyperedge $e\in E$, the cardinality of $e$, denoted by $|e|$, is the number of nodes it contains.
\end{definition}

\begin{definition}[\underline{Degree}]
Given a hypergraph $G=(V,E)$ and a node $v\in V$, the degree of $v$, denoted by $deg(v)$, is the number of hyperedges containing it.
\end{definition}

\begin{definition}[\underline{Neighbour}]
Given a hypergraph $G=(V,E)$ and a node $u\in V$, a node $v\in V\setminus\{u\}$ is a neighbour of $u$ if there exists at least one hyperedge that contains both $u$ and $v$. The set of neighbours of $u$ is denoted by $nb(u)$.
\end{definition}

\begin{figure}[t]
    \centering
    \includegraphics[width=\linewidth]{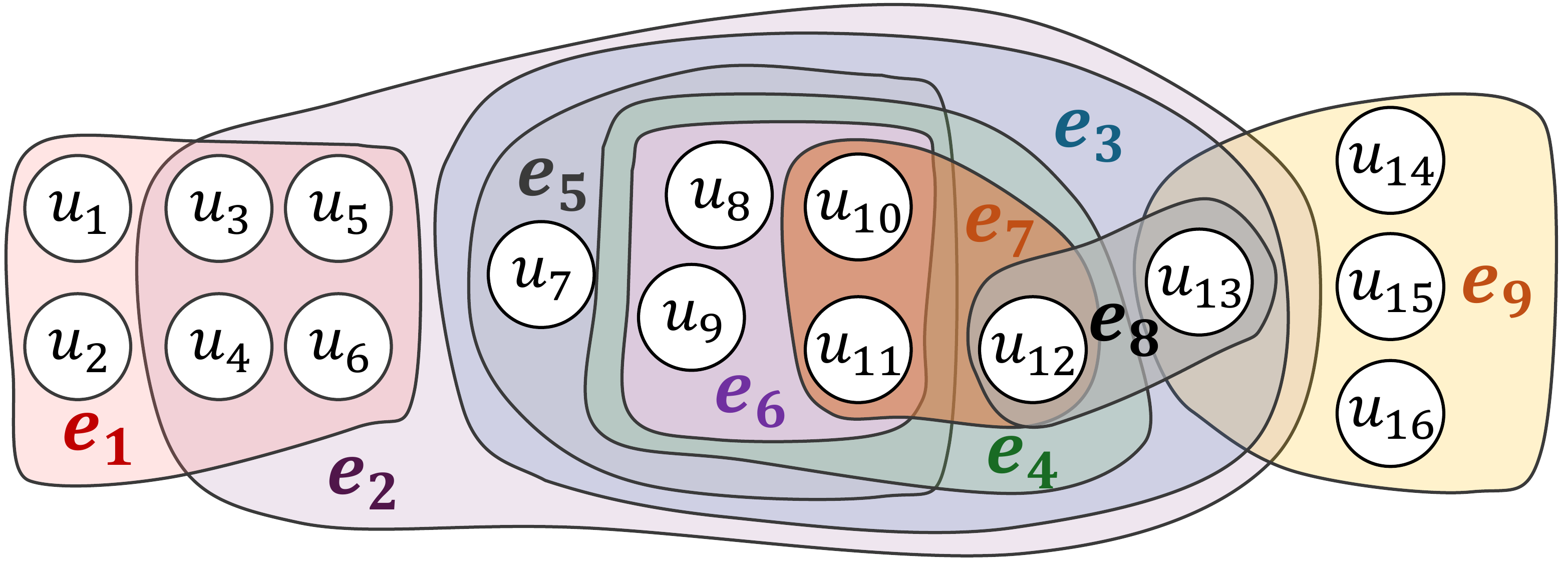}
    \Description{A hypergraph with sixteen nodes and nine overlapping hyperedges, used as the running example for the core models.}
    \caption{Toy example of core models}
    \label{fig:toycore}
\end{figure}

\begin{example}
Figure~\ref{fig:toycore} illustrates a hypergraph $G=(V,E)$ with $16$ nodes and $9$ hyperedges. The cardinality of hyperedge $e_1$ is $6$ since it contains $6$ nodes $\{u_1,\cdots,u_6\}$. The degree of $u_8$ is $5$, because $u_8$ participates in $5$ hyperedges, $\{e_2, \cdots, e_6\}$. The nodes sharing at least one hyperedge with $u_8$ are $\{u_3,\cdots,u_7,u_9,\cdots,u_{13}\}$, which form its neighbour set.
\end{example}

We further introduce two concepts: fraction and support.

\begin{definition}[\underline{Fraction}]
Given a hypergraph $G=(V,E)$, a hyperedge $e\in E$, and a set of nodes $V' \subseteq V$, the fraction of $e$ with respect to $V'$, denoted by $\mathcal{F}(e,V')$, is the ratio of the number of nodes in $e$ that are contained in $V'$ to the total number of nodes in $e$, i.e., $\mathcal{F}(e,V') = |e \cap V'|/|e|$.
\end{definition}

The fraction indicates the proportion of $e$ contained in $V'$, ranging from $0$ to $1$.

\begin{definition}[\underline{Support}]
Given a hypergraph $G=(V,E)$ and two nodes $u,v \in V$, the support of $u$ and $v$, denoted by $\mathcal{S}(u,v)$, is the number of hyperedges in $E$ that contain both $u$ and $v$, i.e., $\mathcal{S}(u,v) = |\mathcal{E}(u,v)|$.
\end{definition}

The support captures the co-occurrence of two nodes across hyperedges, representing how frequently they participate in the same hyperedges.

\begin{example}
Given a hypergraph in Figure~\ref{fig:toycore} and the set of nodes $V' = \{u_8,\cdots,u_{12}\}$, consider the hyperedge $e_2$ with $11$ nodes.
Among the $11$ nodes in $e_2$, all $5$ nodes in $V'$ are contained in $e_2$, and thus its fraction is $5/11$.
The support of $u_8$ and $u_9$ is $\mathcal{S}(u_8,u_9)=5$, since they co-occur in the five hyperedges $\{e_2,\cdots,e_6\}$.
\end{example}

We next distinguish between two types of node-based subhypergraphs: strongly-induced and partially-induced subhypergraphs.

\begin{definition}[\underline{Strongly-induced subhypergraph}]
Given a hypergraph $G=(V,E)$ and a set of nodes $V'\subseteq V$, the strongly-induced subhypergraph $G_{\mathrm{s}}[V']$ is the subhypergraph with node set $V'$ and hyperedge set $E'=\{e\in E\mid e\subseteq V'\}$.
\end{definition}

A hyperedge is included in a strongly-induced subhypergraph only if it is entirely contained in $V'$. Thus, every hyperedge included in the strongly-induced subhypergraph remains identical to its corresponding hyperedge in $G$. However, this strict constraint may exclude many hyperedges, potentially resulting in information loss.

\begin{definition}[\underline{Partially-induced subhypergraph}]
Given a hypergraph $G=(V,E)$ and a set of nodes $V'\subseteq V$, the partially-induced subhypergraph $G_{\mathrm{p}}[V']$ is the subhypergraph with node set $V'$ and hyperedge set $
E' = \{ e \cap V' \mid e \in E,\ |e \cap V'| \ge 2 \}$.
\end{definition}

Each restricted hyperedge retains the identity of its original hyperedge. Thus, restrictions derived from distinct original hyperedges are treated as distinct even when they contain the same set of nodes. Note that some models further apply a model-specific retention condition to the restricted hyperedges of $G_p[V']$; in such cases, the model output is a subhypergraph of $G_p[V']$ rather than $G_p[V']$ itself.

A partially-induced subhypergraph allows a hyperedge to be retained in restricted form if at least two of its nodes are contained in $V'$.
However, a retained restricted hyperedge may no longer represent the complete higher-order interaction of its original hyperedge.
Let $e' = e \cap V'$ denote the hyperedge $e$ restricted to $V'$.

\begin{example}
Given a hypergraph in Figure~\ref{fig:toycore} and the node set $V' = \{u_8,\cdots,u_{12}\}$, the strongly-induced subhypergraph consists of the hyperedges $\{e_4,e_6,e_7\}$.
In contrast, the partially-induced subhypergraph with the same node set includes the hyperedges $\{e_2',\cdots,e_7'\}$.
\end{example}

\section{Cohesive Subgraph Discovery Models}\label{sec:model}

In this section, we present cohesive subgraph discovery models for hypergraphs, which are divided into two categories: (1) core-based models; and (2) truss-based models.
Core-based approaches extend the classical $k$-core~\cite{seidman1983network} to hypergraphs by imposing structural constraints, such as degree, neighbours, and other topological properties. In contrast, truss-based approaches build upon the $k$-truss~\cite{cohen2008trusses}, utilising triangle-like structures formed by closely connected node triplets or intersecting hyperedge triplets.

Note that each model provides either \textit{computation}, \textit{decomposition}, or both depending on its objective. The computation process aims to extract a subhypergraph that satisfies a given parameter setting. In contrast, decomposition systematically identifies model-specific cohesion levels of nodes or hyperedges, typically by varying a decomposition parameter while fixing the remaining parameters when necessary~\cite{mancastroppa2023hyper}.

\begin{table*}[t]
\small
\centering
\renewcommand{\arraystretch}{1.2}
\setlength{\tabcolsep}{4pt}

\caption{Comparison across models. Time complexities are reported for computation (C) and decomposition (D) algorithms.}
\label{tab:comparison}

\begin{tabular}{c||l|c|l|c|c}
\hline
\textbf{Types} & \textbf{Models} & \textbf{Task} &
\textbf{Time complexity} & \textbf{Induced.} & \textbf{Imp.} \\
\hline\hline

\multirow{10}{*}{Core}

& {\degk}
& D
& $O(\mathcal{B})$
& \multirow{3}{*}{Strongly}
& Python \\ \cmidrule{2-4} \cmidrule{6-6}

& {\nbr}
& D
& $O(\sum_{v\in V}(deg(v)|nb(v)|+|nb(v)|^2))$
&
& C++ \\ \cmidrule{2-4} \cmidrule{6-6}

& {\kd}
& D
& $O(k^*\sum_{v\in V}(deg(v)|nb(v)|+|nb(v)|^2))$
&
& Python \\ \cmidrule{2-6}

& \multirow{2}{*}{{\kt}}
& C
& $O(|V|+|E|+(1-t)\mathcal{B})$
& \multirow{7}{*}{Partially}
& \multirow{7}{*}{Python} \\ \cmidrule{3-4}

& & D
& $O(\sum_{t\in\mathcal{T}}(c_t^*|V|+|E|+(1-t)\mathcal{B}))$
& & \\ \cmidrule{2-4}

& {\kq}
& C
& $O(\mathcal{B})$
& & \\ \cmidrule{2-4}

& \multirow{2}{*}{{\kg}}
& C
& $O(|e^*|\mathcal{B})$
& & \\ \cmidrule{3-4}

& & D
& $O(g^*|e^*|\mathcal{B})$
& & \\ \cmidrule{2-4}

& {\kgp}
& C
& $O(\tau |V|^2 |E|)$
& & \\ \cmidrule{2-4}

& {\ks}
& C
& $O(|e^*|\mathcal{B})$
& & \\ \cmidrule{1-6}

\multirow{3}{*}{Truss}

& {\kabts}
& C
& $O(\sum_{e\in E}\binom{|e|}{3})$
& Node-pair
& \multirow{3}{*}{C++} \\ \cmidrule{2-5}

& {\kkts}
& D
& $O(|e^*|^3(d^*)^2|V||E|)$
& Edge-wise
& \\ \cmidrule{2-5}

& {\kts}
& D
& $O(T+|E|\Delta_E\log\Delta_E)$
& Hyperedge
& \\ \hline

\end{tabular}

\smallskip

\begin{minipage}{0.98\linewidth}
\footnotesize
($\mathcal{B}$: the sum of all hyperedge cardinalities,
$k^*$: the maximum neighbour-coreness,
$\mathcal{T}$: the set of fraction thresholds,
$|e^*|$: the maximum cardinality,
$g^*$: the maximum support threshold,
$\tau$: the number of alternating rounds,
$d^*$: the maximum degree,
$T$: the hyper-triangle counting time,
$\Delta_E$: the maximum hyperedge degree)
\end{minipage}

\end{table*}

\subsection{Core-based Cohesive Subgraph Models}\label{sec:core_model}

In this paper, core-based models are organised into strongly-induced and partially-induced models based on the type of subhypergraph produced by each model. We first discuss the strongly-induced models.

\subsubsection{Strongly-induced Subhypergraphs}

We begin with three models~\cite{nbrkcore, sun2020fully} that construct subhypergraphs under the relatively simple, strongly induced constraint.

\spara{deg-$\boldsymbol{k}$-core.}
Sun et al.~\cite{sun2020fully} introduced the degree-based $k$-core for hypergraphs. For clarity, we refer to this model as the {\degk}.

\begin{definition}[\underline{{\degk}~\cite{sun2020fully}}]
Given a hypergraph $G=(V,E)$ and a degree threshold $k$, the {\degk}, denoted as $\mathcal{C}^{deg}_{k}$, is the maximal strongly-induced subhypergraph $G_{\mathrm{s}}[V']$ with $V'\subseteq V$ such that every node $v\in V'$ has at least $k$ degree within $G_{\mathrm{s}}[V']$.
\end{definition}

The containment hierarchy $\mathcal{C}^{deg}_{k+1}\subseteq \mathcal{C}^{deg}_{k}$~\cite{sun2020fully} reflects that feasible subhypergraphs are closed under union, ensuring that the maximal {\degk} is unique.

We derive an $O(\mathcal{B})$ time bound for the decomposition, where $\mathcal{B}=\sum_{e\in E}|e|$ denotes the sum of all hyperedge cardinalities in $G$, i.e., the total number of node-hyperedge incidences.
The bound follows because each removed hyperedge triggers degree updates for its incident nodes and each hyperedge is processed at most once.

\begin{example}
Given the hypergraph in Figure~\ref{fig:toycore} and the degree constraint $k=2$, the result of the {\degk} is the strongly-induced subhypergraph consisting of the nodes $\{u_7,\cdots,u_{13}\}$ and the hyperedges $\{e_3,\cdots,e_8\}$.
\end{example}

\spara{nbr-$\boldsymbol{k}$-core.}
N. A. Arafat et al.~\cite{nbrkcore} proposed the {\nbr}, which reflects cohesiveness based on the number of neighbours of each node.

\begin{definition}[\underline{{\nbr}~\cite{nbrkcore}}]
Given a hypergraph $G=(V,E)$ and a neighbour threshold $k$, the {\nbr}, denoted as $\mathcal{C}^{nbr}_{k}$, is the maximal strongly-induced subhypergraph $G_{\mathrm{s}}[V']$ with $V'\subseteq V$ such that every node $v\in V'$ has at least $k$ neighbours within $G_{\mathrm{s}}[V']$.
\end{definition}

The containment hierarchy $\mathcal{C}^{nbr}_{k+1}\subseteq \mathcal{C}^{nbr}_{k}$~\cite{nbrkcore} reflects that feasible subhypergraphs are closed under union, ensuring that the maximal {\nbr} is unique.

The authors also proposed a decomposition algorithm for the {\nbr} based on a peeling procedure. The algorithm iteratively removes a node with the fewest neighbours and recomputes the neighbourhoods of the affected nodes.
For a node $v$, its neighbourhood may be recomputed whenever one of its neighbours is peeled, resulting in at most $|nb(v)|$ recomputations. Each recomputation takes $O(deg(v)+|nb(v)|)$ time, yielding an overall complexity of $O\Bigl(\sum_{v\in V}\bigl(deg(v)|nb(v)|+|nb(v)|^2\bigr)\Bigr)$.

\begin{example}
For the hypergraph shown in Figure~\ref{fig:toycore} with the neighbour threshold $k=4$, the {\nbr} returns the strongly-induced subhypergraph containing the nodes $\{u_1,\cdots,u_{13}\}$ and the hyperedges $\{e_1,\cdots,e_8\}$.
\end{example}

\spara{$\boldsymbol{(k,d)}$-core.}
The {\kd}, proposed by N. A. Arafat et al.~\cite{nbrkcore}, extends the {\nbr} by considering both the number of neighbours and the degree of each node. With these two parameters, the model jointly constrains the number of neighbours and node degree.
The formal definition is as follows:

\begin{definition}[\underline{{\kd}~\cite{nbrkcore}}]
Given a hypergraph $G=(V,E)$, a neighbour threshold $k$, and a degree threshold $d$, the {\kd}, denoted as $\mathcal{C}_{k,d}$, is the maximal strongly-induced subhypergraph $G_{\mathrm{s}}[V']$ with $V'\subseteq V$ such that every node $v\in V'$ has at least $k$ neighbours and at least $d$ degree within $G_{\mathrm{s}}[V']$.
\end{definition}

The containment hierarchy of the $(k,d)$-core in both $k$ and $d$~\cite{nbrkcore} reflects that feasible subhypergraphs are closed under union, ensuring a unique maximal core.

The decomposition of the {\kd} is more involved than that of the {\nbr}. The algorithm first computes the {\nbr} decomposition and then, for each neighbour threshold $k$ up to the maximum neighbour-coreness $k^*$, constructs the corresponding {\nbr} and performs degree-based peeling while preserving the neighbour constraint.
The original work does not provide an explicit worst-case time bound for the complete algorithm.
We therefore derive a coarse upper bound for the repeated peeling phase. Under the same neighbourhood-recomputation assumption used in the analysis of {\nbr} peeling, this phase can be bounded by $O\Bigl(\sum_{k=1}^{k^*}\sum_{v\in V_k}\bigl(\deg_{V_k}(v)|nb_{V_k}(v)|+|nb_{V_k}(v)|^2\bigr)\Bigr)$, which is further bounded by $O\Bigl(k^*\sum_{v\in V}\bigl(deg(v)|nb(v)|+|nb(v)|^2\bigr)\Bigr)$.

\begin{example}
In Figure~\ref{fig:toycore} with the neighbour threshold $k=4$ and the degree threshold $d=2$, the {\kd} returns the strongly-induced subhypergraph which includes the nodes $\{u_7,\cdots,u_{13}\}$ and the hyperedges $\{e_3,\cdots,e_8\}$.
\end{example}

\subsubsection{Partially-induced Subhypergraphs}
We next introduce five core-based models~\cite{bu2023hypercore,kgcore,kim2025user, kim2025beyond, lee2023k} defined on partially-induced subhypergraphs, each imposing different structural constraints.

\spara{$\boldsymbol{(k,t)}$-hypercore.}
To relax the strict condition of the strongly-induced subhypergraph in {\degk}, F. Bu et al.~\cite{bu2023hypercore} proposed the {\kt}, which introduces a fraction threshold $t$ such that a hyperedge is preserved only if at least a fraction $t$ of its nodes remain.
This relaxes the strongly-induced retention rule of the deg-$k$-core by allowing partially retained hyperedges that satisfy the fraction threshold.

\begin{definition}[\underline{{\kt}~\cite{bu2023hypercore}}]
Given a hypergraph $G=(V,E)$, a degree threshold $k$, and a fraction threshold $t$, the {\kt}, denoted as $\mathcal{C}_{k,t}$, is the maximal subhypergraph $C=(V',E')$ of $G_{\mathrm{p}}[V']$ with $V'\subseteq V$ such that every node $v\in V'$ has at least $k$ degree in $C$ where $E' = \{ e \cap V' \mid e \in E,\ |e \cap V'| \ge 2,\ F(e,V') \ge t \}$.
\end{definition}

The containment hierarchy of the $(k,t)$-hypercore in $k$ and $t$~\cite{bu2023hypercore} reflects that feasible subhypergraphs are closed under union, ensuring a unique maximal core.

Three algorithmic tasks were proposed for the {\kt}: one computation task for a fixed parameter pair and two decomposition tasks, one along each parameter dimension.
For fixed $(k,t)$, a single {\kt} can be computed in $O(|V|+|E|+(1-t)\cdot \mathcal{B})$ time.
This computation repeatedly removes nodes and hyperedges that violate the degree and hyperedge-retention constraints until no further removal is required.
For a fixed $t$, the $t$-hypercoreness of all nodes, and equivalently all {\kt}s over $k$, can be computed in $O(c_t^*|V|+|E|+(1-t)\cdot \mathcal{B})$ time, where $c_t^*$ is the maximum $t$-hypercoreness.
This decomposition increases $k$ and assigns each node the largest degree threshold at which it remains in the core.
For a fixed $k$, the $k$-fraction $f_k(v)=\max\{t\in[0,1]\mid v\in\mathcal{C}_{k,t}\}$ of every node, and thus all {\kt}s over $t$, can be computed in $O(\mathcal{B})$ time.
This decomposition tightens the fraction threshold $t$ and records, for each node, the largest threshold at which it remains in the core.

\begin{example}
In Figure~\ref{fig:toycore} with the degree threshold $k=2$ and the fraction threshold $t=0.4$, the {\kt} identifies the partially-induced subhypergraph composed of the nodes $\{u_3,\cdots,u_{13}\}$ and the hyperedges $\{e_1',\cdots,e_8'\}$.
\end{example}

\spara{$\boldsymbol{(k,q)}$-core.}
J. Lee et al.~\cite{lee2023k} introduced the {\kq}, which incorporates both node degree and hyperedge cardinality as structural constraints. By projecting the hypergraph into a bipartite graph between nodes and hyperedges, the {\kq} follows the same pruning process as the {\ab}~\cite{alphabeta} on bipartite graphs.

\begin{definition}[\underline{{\kq}~\cite{lee2023k}}]
Given a hypergraph $G=(V,E)$, a degree threshold $k$, and a cardinality threshold $q$, the {\kq}, denoted as $\mathcal{C}_{k,q}$, is the maximal subhypergraph $C=(V',E')$ of $G_{\mathrm{p}}[V']$ with $V'\subseteq V$ such that every node $v\in V'$ has at least $k$ degree in $C$ and $E'=\{e\cap V' \mid e\in E,\ |e\cap V'|\ge q\}$.
\end{definition}

Although not stated explicitly as a containment property, the $(k,q)$-core becomes nested as either $k$ or $q$ increases, and its feasible subhypergraphs are closed under union, ensuring that the maximal $(k,q)$-core is unique.

In~\cite{lee2023k}, only a computation algorithm for obtaining the {\kq} with a given parameter pair $(k,q)$ is provided. The algorithm repeatedly removes nodes with degree less than $k$ and hyperedges with cardinality less than $q$ until no violation remains. Since removing a node decreases the cardinalities of its incident hyperedges, while removing a hyperedge decreases the degrees of its incident nodes, each node-hyperedge incidence is processed at most a constant number of times. The time complexity is not explicitly analysed in~\cite{lee2023k}; based on this pruning process, we derive an $O(\mathcal{B})$ bound.

\begin{example}
Given the hypergraph in Figure~\ref{fig:toycore}, the degree threshold $k=2$ and the cardinality threshold $q=5$, the {\kq} identifies the partially-induced subhypergraph consisting of the nodes $\{u_7,\cdots,u_{13}\}$ and the hyperedges $\{e_2',\cdots,e_5'\}$.
\end{example}

\spara{$\boldsymbol{(k,g)}$-core.}
While previous models rely either on degree or on the number of neighbours, D. Kim et al.~\cite{kgcore} shifted the focus to how strongly a node interacts with its neighbours.
They defined $g$-neighbours as those whose interaction strength with a node satisfies a given threshold $g$.
\begin{definition}[\underline{$g$-neighbours}]
Given a hypergraph $G=(V,E)$, a support threshold $g$, and a node $v\in V$, the $g$-neighbours of $v$ are the neighbours whose support with $v$ is at least $g$, i.e., $nb_g(v) = \{u\in nb(v) \mid \mathcal{S}(u,v)\ge g\}$.
\end{definition}

When this definition is applied to a subhypergraph, both $nb(v)$ and $\mathcal{S}(u,v)$ are evaluated within that subhypergraph. Based on this notion of $g$-neighbours, the {\kg} is formally defined as follows:

\begin{definition}[\underline{{\kg}~\cite{kgcore}}]
Given a hypergraph $G=(V,E)$, a neighbour threshold $k$, and a support threshold $g$, the {\kg}, denoted as $\mathcal{C}_{k,g}$, is the maximal partially-induced subhypergraph $G_{\mathrm{p}}[V']$ with $V'\subseteq V$ such that every node $v\in V'$ has at least $k$ $g$-neighbours within $G_{\mathrm{p}}[V']$.
\end{definition}

The containment hierarchy of the $(k,g)$-core in both $k$ and $g$~\cite{kgcore} reflects that feasible subhypergraphs are closed under union, so the maximal $(k,g)$-core is unique.

The {\kg} is provided with both a computation and a decomposition algorithm.
The computation algorithm takes $O(|e^*|\cdot\mathcal{B})$ time, where $|e^*|$ denotes the maximum hyperedge cardinality in $G$.
The dominant cost arises from computing and updating the $g$-neighbours during peeling, where processing each node-hyperedge incidence requires examining at most $|e^*|-1$ other nodes in the hyperedge. The decomposition algorithm performs the bucket-based peeling procedure for each support threshold up to the maximum value $g^*$, and thus takes $O(g^*\cdot|e^*|\cdot\mathcal{B})$ time.

\begin{example}
When the neighbour threshold is $k=4$ and the support threshold is $g=2$, the {\kg} produces the partially-induced subhypergraph consisting of the nodes $\{u_7,\cdots,u_{13}\}$ and the hyperedges $\{e_2',\cdots,e_8'\}$ in Figure~\ref{fig:toycore}.
$u_3$ is removed because it has only three $g$-neighbours, namely $u_4$, $u_5$, and $u_6$, and therefore fails to satisfy the threshold $k=4$.
\end{example}

\spara{$\boldsymbol{(k,g,p)}$-core.}
Extending the {\kg}, H. Kim et al.~\cite{kim2025beyond} proposed the {\kgp}, which adds a participation constraint to avoid retaining hyperedges when only a small fraction of their nodes remains. The model introduces a fraction threshold $p$ and preserves a hyperedge only when a sufficient proportion of its nodes remain.

\begin{definition}[\underline{{\kgp}~\cite{kim2025beyond}}]
Given a hypergraph $G=(V,E)$, a neighbour threshold $k$, a support threshold $g$, and a fraction threshold $p$, the $(k,g,p)$-core, denoted as $C_{k,g,p}$, is the maximal subhypergraph $C=(V',E')$ of $G_{\mathrm{p}}[V']$, with $V'\subseteq V$, where
$E'=\{e\cap V' \mid e\in E,\ |e\cap V'|\ge 2,\ F(e,V')\ge p\}$
such that every node $v\in V'$ has at least $k$ $g$-neighbours within $C$.
\end{definition}

The containment hierarchy of the $(k,g,p)$-core in $k$, $g$, and $p$~\cite{kim2025beyond} reflects that feasible subhypergraphs are closed under union, so the maximal $(k,g,p)$-core is unique.

For the {\kgp}, only computation algorithms are provided.
The fraction constraint on hyperedges and the $g$-neighbour constraint on nodes interact: discarding a hyperedge may invalidate $g$-neighbour relationships, while removing nodes may cause additional hyperedges to violate the fraction constraint.
The algorithm repeatedly performs hyperedge and node peeling, where each round removes hyperedges violating the fraction constraint and nodes violating the g-neighbour constraint, until no further violations occur. The time complexity of the {\kgp} is $O(\tau\cdot |V|^2\cdot |E|)$, where $\tau\le\min(|V|,|E|)$ denotes the number of rounds.

\begin{example}
Considering Figure~\ref{fig:toycore} with the neighbour threshold $k=4$, the support threshold $g=2$, and the fraction threshold $p=0.8$, the {\kgp} returns the partially-induced subhypergraph with the node set $\{u_7,\cdots,u_{12}\}$ and the hyperedge set $\{e_3',\cdots,e_7'\}$.
Compared with the {\kg} result, applying the fraction constraint removes $e_2$, which triggers a cascading removal of $u_{13}$ and finally $e_8$.
\end{example}

\spara{$\boldsymbol{(k,s)}$-core.}
To further mitigate the dominance of large hyperedges, H. Kim et al.~\cite{kim2025user} proposed the {\ks}, which quantifies the strength of interactions among neighbours using scores adjusted for hyperedge size. The definition is as follows:

\begin{definition}[\underline{Decayed co-strength (\DCS)}]
Given a hypergraph $G=(V,E)$, a decaying factor $c$, and two nodes $u,v \in V$, the decayed co-strength between $u$ and $v$, denoted as $\DCS(u,v,c)$, is the interaction strength of $u$ and $v$ adjusted by hyperedge size, i.e., $\DCS(u,v,c) = \sum_{e \in \mathcal{E}(u,v)} \frac{1}{|e|^c}$.
\end{definition}

A neighbour whose $\DCS$ with $v$ is at least a threshold $s$ is called an $s$-neighbour.

\begin{definition}[\underline{$s$-neighbours}]
Given a hypergraph $G=(V,E)$, an interaction-strength threshold $s$, a decaying factor $c$, and a node $v\in V$, the $s$-neighbours of $v$, denoted by $nb_s(v)$, are the neighbours with decayed co-strength at least $s$, i.e., $nb_s(v)=\{u\in nb(v) \mid \DCS(u,v,c)\ge s\}$.
\end{definition}

The {\ks} then requires each node to have at least $k$ $s$-neighbours.

\begin{definition}[\underline{{\ks}~\cite{kim2025user}}]
Given a hypergraph $G=(V,E)$, a neighbour threshold $k$, an interaction-strength threshold $s$, and a decaying factor $c$, the {\ks}, denoted as $\mathcal{C}_{k,s}$, is the maximal partially-induced subhypergraph $G_{\mathrm{p}}[V']$ with $V'\subseteq V$ such that every node $v \in V'$ has at least $k$ $s$-neighbours within $G_{\mathrm{p}}[V']$.
\end{definition}

The containment hierarchy of the $(k,s)$-core in both $k$ and $s$~\cite{kim2025user} reflects that feasible subhypergraphs are closed under union, so the maximal $(k,s)$-core is unique.

Similar to the {\kgp}, only a computation algorithm, based on iterative peeling, is provided. The algorithm takes $O(|e^*|\cdot\mathcal{B})$ time: computing the {\DCS} values requires each node to scan its incident hyperedges together with their at most $|e^*|-1$ nodes, and each removal during peeling updates the $s$-neighbour counts of the affected nodes, both of which are bounded by $O(|e^*|\cdot\mathcal{B})$.

\begin{example}
In Figure~\ref{fig:toycore}, with the neighbour threshold $k=4$, the interaction-strength threshold $s=0.3$, and the decaying factor $c=1$, the {\ks} returns the partially-induced subhypergraph consisting of the node set $\{u_7,\cdots,u_{12}\}$ and the hyperedge set $\{e_2',\cdots,e_7'\}$.
For instance, $u_{13}$ has only one $s$-neighbour, $u_{12}$, with $\DCS(u_{12},u_{13},1)=\frac{1}{11}+\frac{1}{7}+\frac{1}{2}\approx0.73$ via $e_2$, $e_3$, and $e_8$, whereas any other neighbour such as $u_{11}$ gives $\DCS(u_{11},u_{13},1)=\frac{1}{11}+\frac{1}{7}\approx0.23<s$.
Hence $u_{13}$ is removed for having fewer than $k=4$ $s$-neighbours.
\end{example}

\subsection{Truss-based Cohesive Subgraph Models}

Truss-based models capture cohesiveness through triangle structures in hypergraphs.
We introduce three representative models~\cite{qin2025truss, wang2024parallel, wang2022efficient}.

\spara{$\boldsymbol{(k,\alpha,\beta)}$-truss.}
In pairwise graphs, a triangle is naturally defined by three edges connecting three nodes.
In hypergraphs, however, this notion becomes less straightforward since hyperedges may involve more than two nodes.
To address this, X. Wang et al.~\cite{wang2022efficient} redefined a triangle in a hypergraph as a set of three nodes that are pairwise connected through shared hyperedges.
The formal definition of a triangle is as follows:

\begin{definition}[\underline{$(\alpha,\beta)$-triangle}]
Given a hypergraph $G=(V,E)$, an intersection threshold $\alpha$, and a union threshold $\beta$, the $(\alpha,\beta)$-triangle, denoted as $\triangle_{\alpha,\beta}$, is a triple of nodes $u, v, w\in V$ such that the intersection of their pairwise incident hyperedges contains at least $\alpha$ hyperedges, while their union contains at least $\beta$ hyperedges, i.e., $|\mathcal{E}(u,v)\cap\mathcal{E}(v,w)\cap\mathcal{E}(w,u)|\ge \alpha$ and $|\mathcal{E}(u,v)\cup\mathcal{E}(v,w)\cup\mathcal{E}(w,u)|\ge \beta$.
\end{definition}

This triangle concept allows us to quantify the connection strength between two nodes by counting the number of such triangles in which both nodes participate.

\begin{definition}[\underline{$(\alpha,\beta)$-support}]
Given a hypergraph $G=(V,E)$, a set of node pairs $P$, an intersection threshold $\alpha$, and a union threshold $\beta$, the $(\alpha,\beta)$-support of a node pair $(u,v)\in P$, denoted as $\mathcal{S}_{\alpha,\beta}(u,v;P)$, is the number of $(\alpha,\beta)$-triangles containing $(u,v)$ whose three node pairs all belong to $P$.
\end{definition}

Based on this notion of support, the {\kabts} seeks a maximal node-pair set $P_k$ such that every pair in $P_k$ has $(\alpha,\beta)$-support of at least $k$.
Since the original definition specifies only the node-pair set $P_k$, we represent the result as a subhypergraph by collecting all nodes appearing in $P_k$ and taking the hyperedges induced by those node pairs.
Consequently, a node pair co-occurring in a retained restricted hyperedge does not necessarily belong to $P_k$.

\begin{definition}[\underline{{\kabts}~\cite{wang2022efficient}}]
Given a hypergraph $G=(V,E)$, an $(\alpha,\beta)$-support threshold $k$, an intersection threshold $\alpha$, and a union threshold $\beta$, let $P_k$ be a maximal set of co-occurring node pairs such that every pair $(u,v)\in P_k$ satisfies $\mathcal{S}_{\alpha,\beta}(u,v;P_k)\ge k$.
The {\kabts}, denoted as $\mathcal{T}_{k,\alpha,\beta}$, is represented as the node-pair-induced subhypergraph $(V',E')$, where $V'=\bigcup_{(u,v)\in P_k}\{u,v\}$ and $E'=\{e \cap V' \mid e\in E, \exists (u,v)\in P_k,\ \{u,v\}\subseteq e\}$.
\end{definition}

Although not stated explicitly in the original paper, the feasible node-pair sets are closed under union, making $P_k$, and hence $\mathcal{T}_{k,\alpha,\beta}$, unique.

The computation algorithm follows two strategies. The first transforms the hypergraph into a clique-expanded pairwise graph and takes $O\left(|\mathcal{E}^*|\cdot(\sum_{e\in E}|e|^2)^{1.5}\right)$ time, where $|\mathcal{E}^*|=\max_{u,v\in V}|\mathcal{E}(u,v)|$.
The second, applicable when $\alpha\ge1$, constructs a node-pair projection graph and enumerates node triples within each hyperedge, resulting in time complexity of $O\left(\sum_{e\in E}\binom{|e|}{3}\right)$.

\begin{figure}[t]
    \centering
    \begin{subfigure}[b]{0.50\linewidth}
        \centering
        \includegraphics[width=\linewidth]{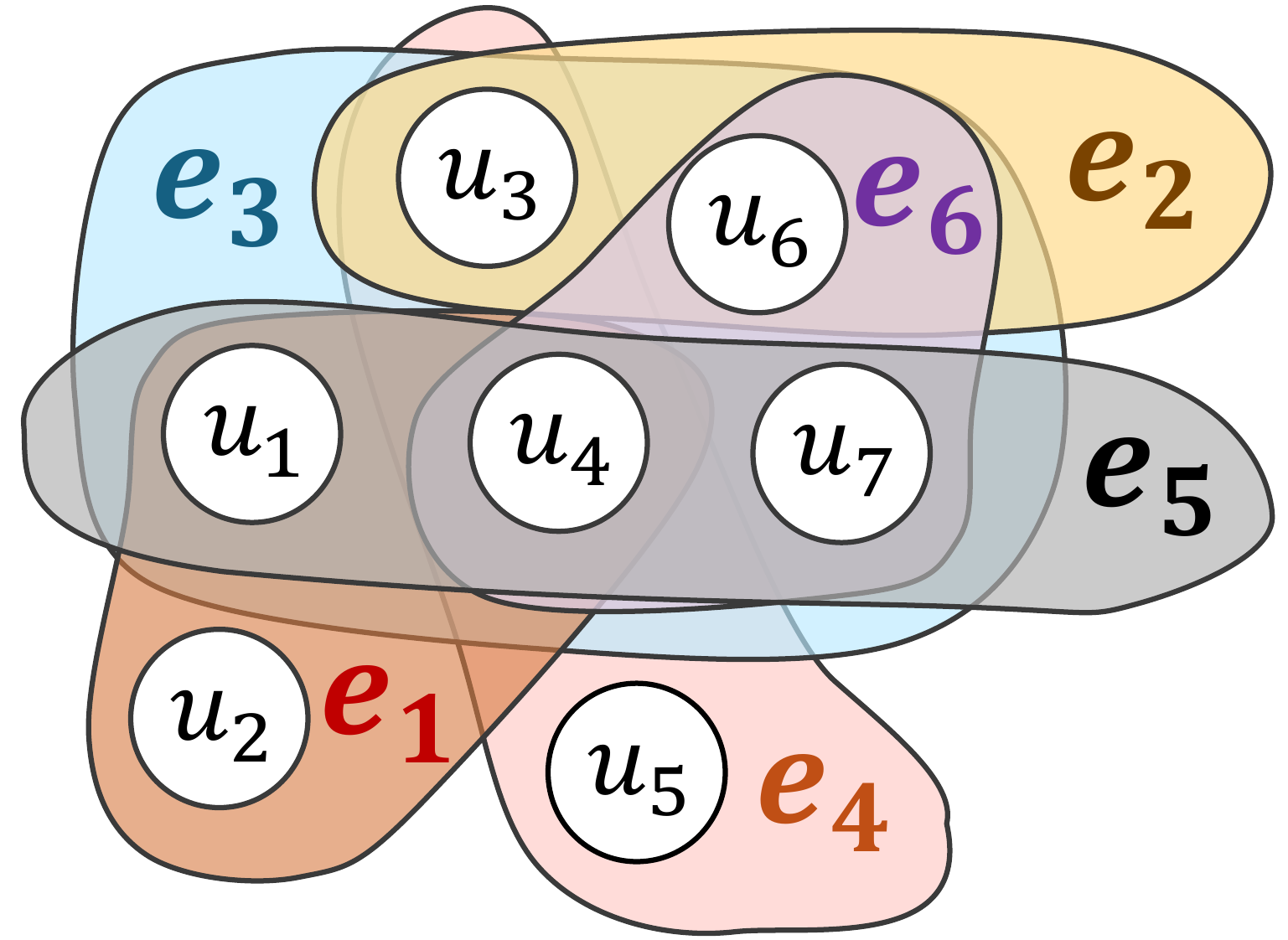}
        \caption{Hypergraph}
        \label{fig:toytruss}
    \end{subfigure}
    \hfill
    \begin{subfigure}[b]{0.47\linewidth}
        \centering
        \includegraphics[width=\linewidth]{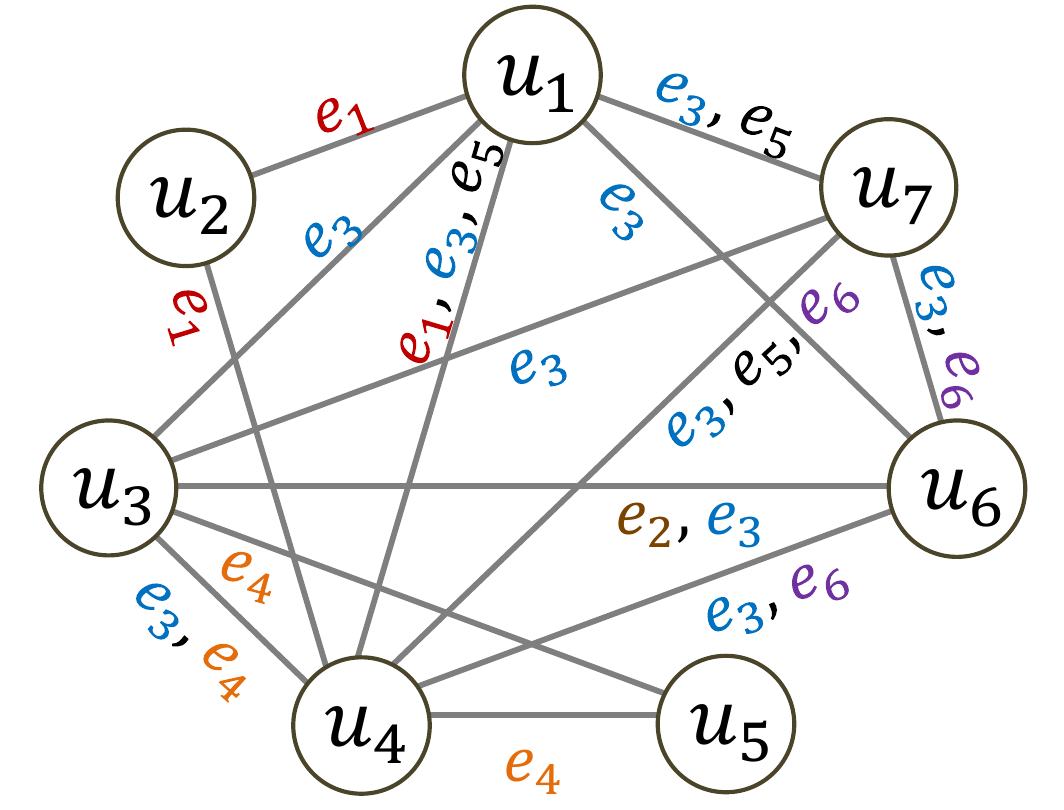}
        \caption{Clique expansion}
        \label{fig:toytruss_clique}
    \end{subfigure}
    \Description{Left: a hypergraph with seven nodes and six hyperedges. Right: its clique expansion with each edge labelled by the hyperedges containing both endpoints.}
    \caption{Toy example of truss models: (a) a hypergraph with $7$ nodes and $6$ hyperedges, and (b) its clique expansion, where two nodes are connected by a single edge if they co-occur in at least one hyperedge, and each edge is annotated with $\mathcal{E}(u,v)$, the set of hyperedges containing both endpoints (e.g., $\mathcal{E}(u_1,u_4)=\{e_1,e_3,e_5\}$).}
    \label{fig:toytruss_all}
\end{figure}

\begin{example}
Figure~\ref{fig:toytruss} shows a hypergraph with $7$ nodes and $6$ hyperedges.
Consider the $(\alpha,\beta)$-support threshold $k=1$, the intersection threshold $\alpha=2$, and the union threshold $\beta=3$.
The only $(\alpha,\beta)$-triangles are $(u_1,u_4,u_7)$ and $(u_4,u_6,u_7)$.
For $(u_1,u_4,u_7)$, the three pairwise hyperedge sets have the intersection $\{e_3,e_5\}$ and the union $\{e_1,e_3,e_5,e_6\}$, whereas those of $(u_4,u_6,u_7)$ have the intersection $\{e_3,e_6\}$ and the union $\{e_3,e_5,e_6\}$.
Therefore, $(u_4,u_7)$ has $(\alpha,\beta)$-support $2$, while $(u_1,u_4)$, $(u_1,u_7)$, $(u_4,u_6)$, and $(u_6,u_7)$ each have support $1$.
After peeling all pairs with $(\alpha,\beta)$-support less than $k$, the maximal surviving pair set is $P_k=\{(u_1,u_4),(u_1,u_7),(u_4,u_7),(u_4,u_6),(u_6,u_7)\}.$
Consequently, the nodes incident to these pairs are $\{u_1,u_4,u_6,u_7\}$, and the corresponding node-pair-induced subhypergraph contains the hyperedges $\{e_1',e_3',e_5',e_6'\}$.
\end{example}

\spara{$\boldsymbol{(k_{in},k_{out})}$-truss.}
Since $(\alpha,\beta)$-triangles are merely evaluated by their co-occurrence in hyperedges, they fail to distinguish cases where the distribution of interactions among node pairs within a triangle is imbalanced.
To address this, M. Wang et al.~\cite{wang2024parallel} defined the following triangle structure that reflects the distribution of hyperedges by counting triangles for each hyperedge.
Note that $v^{e_i}$ represents node $v$ within hyperedge $e_i$, and $e_i(u,v)$ denotes the node pair $(u,v)$ contained in $e_i$.
$nb_{e_i}(v)$ refers to the set of neighbours of $v$ within $e_i$.

\begin{definition}[\underline{Inner/Outer-triangle}]
Given a hypergraph $G=(V,E)$, let $(u^{e_i},v^{e_j},w^{e_k})$ be a triangle defined over node-hyperedge pairs.
This triangle is called an inner-triangle, denoted by $\triangle_{in}$, if all three node-hyperedge pairs come from the same hyperedge, i.e., $e_i=e_j=e_k$.
Otherwise, if the triangle uses at least two distinct hyperedges among $e_i,e_j,e_k$, it is called an outer-triangle, denoted by $\triangle_{out}$.
\end{definition}

Based on these triangles, inner/outer-support measures are defined.

\begin{definition}[\underline{Inner/Outer-support of node pair}]
Given a hypergraph $G=(V,E)$ and a node pair $e_i(u,v)$, where $e_i\in E$ and $u,v\in V$, the inner/outer-support of $e_i(u,v)$, denoted as $\mathcal{S}_{in}(e_i,u,v)$/$\mathcal{S}_{out}(e_i,u,v)$, is the number of inner/outer-triangles that contain the labelled node pair $e_i(u,v)$, i.e., $\mathcal{S}_{in}(e_i,u,v)=|\{\triangle_{in}\mid e_i(u,v)\in \triangle_{in}\}|$, $\mathcal{S}_{out}(e_i,u,v)=|\{\triangle_{out}\mid e_i(u,v)\in \triangle_{out}\}|$.
\end{definition}

\begin{definition}[\underline{Inner/Outer-support of node}]
Given a hypergraph $G=(V,E)$ and a node $v\in e_i$ where $e_i\in E$, the inner/outer-support of $v$, denoted as $\mathcal{S}_{in}(e_i, v)$/$\mathcal{S}_{out}(e_i, v)$, is the maximum inner/outer-support of the node pairs that contain $v$ in $e_i$, i.e., $\mathcal{S}_{in}(e_i, v)=\max_{u\in nb_{e_i}(v)}{\mathcal{S}_{in}(e_i, u,v)}$, $\mathcal{S}_{out}(e_i, v)=\max_{u\in nb_{e_i}(v)}{\mathcal{S}_{out}(e_i, u,v)}$.
\end{definition}

Based on these support measures, the {\kkts} is defined by requiring that each node pair within every hyperedge has inner-support of at least $k_{in}$, and each node within every hyperedge has at least $k_{out}$ outer-support.
Formally:

\begin{definition}[\underline{{\kkts}~\cite{wang2024parallel}}]
Given a hypergraph $G=(V,E)$, an inner-support threshold $k_{in}$, and an outer-support threshold $k_{out}$, the {\kkts}, denoted by $\mathcal{T}_{k_{in},k_{out}}=(V_{\mathcal{T}},E_{\mathcal{T}})$, is the maximal subhypergraph in which each hyperedge in $E_{\mathcal{T}}$ is obtained by first pruning entire hyperedges according to the $k_{in}$ condition and then pruning individual node-hyperedge incidences according to the $k_{out}$ condition, while preserving the identity of each remaining hyperedge.
$V_{\mathcal{T}}$ consists of all nodes appearing in at least one retained restricted hyperedge.
In $\mathcal{T}_{k_{in},k_{out}}$, every retained node pair $(u,v)\in e_i$ satisfies $\mathcal{S}_{in}(e_i,u,v)\ge k_{in}$, $\mathcal{S}_{out}(e_i,u)\ge k_{out}$, and $\mathcal{S}_{out}(e_i,v)\ge k_{out}$.
\end{definition}

The original model operates on node-hyperedge incidences and may remove a node from one hyperedge while retaining it in another.
We refer to this output form as an edge-wise restricted subhypergraph.
For a consistent representation across models, we report its output as the node set consisting of all nodes that remain in at least one hyperedge and the hyperedge set consisting of the corresponding restricted hyperedges.
This preserves the original model's incidence-level result and differs from a partially-induced subhypergraph generated from a single global node set.

Since the union of any two feasible $(k_{in},k_{out})$-trusses is feasible, any maximal solution equals the largest feasible subhypergraph~\cite{wang2024parallel}; hence, $\mathcal{T}_{k_{in},k_{out}}$ is unique.

\cite{wang2024parallel} provides a parallel decomposition algorithm. A sequential implementation takes $O(|e^*|^3\cdot(d^*)^2\cdot|V|\cdot|E|)$ time, corresponding to the total work of the parallel algorithm. This bound arises because the peeling process may perform $O(|E|\cdot|e^*|)$ removal steps, while repeatedly examining labelled node pairs and updating their inner- and outer-supports through the incident hyperedges and co-members.
\cite{wang2024parallel} also presents a parallel algorithm for updating trussness in dynamic hypergraphs.

\begin{example}
In Figure~\ref{fig:toytruss}, with the inner-support threshold $k_{in}=1$ and the outer-support threshold $k_{out}=5$, the {\kkts} identifies the edge-wise restricted subhypergraph whose node set is $\{u_1,u_4,u_6,u_7\}$ and whose retained restricted hyperedges are derived from $\{e_3,e_5,e_6\}$ while preserving their original identities.
Both support measures can be read off the clique expansion in Figure~\ref{fig:toytruss_clique}: for the pair $e_5(u_1,u_4)$, the third member $u_7$ of $e_5$ yields one inner-triangle, i.e., $\mathcal{S}_{in}(e_5,u_1,u_4)=1$, whereas the outer-support combines the numbers of connections to a common neighbour, e.g., $u_7$ alone contributes $|\mathcal{E}(u_1,u_7)|\cdot|\mathcal{E}(u_4,u_7)|-1=2\cdot3-1=5$ outer-triangles.
In contrast, $u_2$ reaches its common neighbours only through $e_1$, so its outer-support stays below $k_{out}=5$ and its incidence in $e_1$ is removed.
\end{example}

\spara{Hyper $\boldsymbol{k}$-truss.}
Previous hypergraph truss models defined triangles in a node-centric manner.
However, Qin et al.~\cite{qin2025truss} defined triangles as triples of hyperedges, inspired by the fact that trusses in pairwise graphs are inherently edge-centric.
The formal definition of the triangle is as follows.

\begin{definition}[\underline{Hyper-triangle}]
Given a hypergraph $G=(V,E)$, the hyper-triangle, denoted as $\triangle_H$, is a triple of hyperedges $e_x, e_y, e_z\in E$ such that each pair of hyperedges shares at least one node, while the intersection of all three is empty, i.e., $e_x\cap e_y\neq \emptyset$, $ e_y\cap e_z\neq \emptyset$, $ e_z\cap e_x\neq \emptyset$, and $ e_x\cap e_y\cap e_z= \emptyset$.
\end{definition}

Based on this notion, the hyper-support of a hyperedge is defined as the number of such triangles it participates in.

\begin{definition}[\underline{Hyper-support}]
Given a hypergraph $G=(V,E)$, the hyper-support of a hyperedge $e\in E$, denoted as $\mathcal{S}_H(e)$, is the number of hyper-triangles that contain hyperedge $e$, i.e., $\mathcal{S}_H(e)=|\{\triangle_H \mid e\in\triangle_H,\ \triangle_H\subseteq E\}|$.
\end{definition}

Building on this measure, the {\kts} requires each hyperedge to maintain at least $k-2$ hyper-support.

\begin{definition}[\underline{{\kts}~\cite{qin2025truss}}]
Given a hypergraph $G=(V,E)$ and a truss parameter $k$, the {\kts}, denoted by $\mathcal{T}_k$, is the maximal hyperedge-induced subhypergraph $G[E']=(V',E')$, where $E'\subseteq E$ and $V'=\bigcup_{e\in E'}e$, such that every hyperedge $e\in E'$ has at least $k-2$ hyper-support within $G[E']$.
\end{definition}

Although not stated explicitly in the original paper, feasible Hyper $k$-trusses are closed under union, so the maximal {\kts} is unique.

The decomposition algorithm of {\kts} uses a prefix forest to organise hyperedges by their node sets and reduce redundant computations during hyper-triangle counting. The overall time complexity is
$O(T+|E|\Delta_E\log\Delta_E)$,
where $T$ denotes the hyper-triangle counting time and
$\Delta_E$ denotes the maximum hyperedge degree, i.e., the maximum number of hyperedges that overlap with a hyperedge.
For prefix-forest-based counting, the bound is $O(C^3|E|^3/(|V|x))$, where $C$ is the average hyperedge cardinality and $x$ is the number of trees in the forest~\cite{qin2025truss}.

\begin{example}
Given the hypergraph in Figure~\ref{fig:toytruss} and the truss parameter $k=3$, the {\kts} returns the subhypergraph with nodes $\{u_3,\cdots,u_7\}$ and hyperedges $\{e_2,e_4,e_6\}$ since $e_2$, $e_4$, and $e_6$ form a hyper-triangle, satisfying hyper-support $1=3-2$.
\end{example}
\section{Model Relations}\label{sec:model_relation}
In this section, we discuss structural relations among the cohesive subgraph models introduced in Section~\ref{sec:model}. These relations clarify how additional constraints, induced-subhypergraph semantics, and interaction-strength definitions affect the resulting subhypergraphs. We first focus on core-based models, where several containment and reduction relations hold under compatible semantics. Unless otherwise stated, containment relations between models with different subhypergraph semantics refer to containment of their returned node sets; that is, $C_1\subseteq C_2$ denotes $V(C_1)\subseteq V(C_2)$.

\spara{Two branches of core models.}
The eight core-based models can be organised based on two aspects of their definitions.

The first aspect is the induced subhypergraph type, either strongly induced or partially induced. A hyperedge is required to be fully contained in the selected node set in the former, whereas only a subset of its nodes may remain in the latter.
Partially-induced models further differ in the condition for including hyperedges. The {\kt} and {\kgp} use the fraction of nodes remaining from the original hyperedge, whereas the {\kq} uses the number of remaining nodes.
The second aspect is the measure of node cohesiveness, which is based on either degree or the number of neighbours.
The {\degk}, the {\kt}, and the {\kq} constrain the \emph{degree} of a node, i.e., the number of incident hyperedges, whereas the {\nbr}, the {\kg}, the {\kgp}, and the {\ks} constrain the \emph{neighbourhood} of a node, i.e., the number of distinct co-occurring nodes, possibly under a qualification rule on the strength of each co-occurrence.
This yields two branches of core models, each descending from a root model with strongly induced semantics: a \emph{degree branch} rooted at the {\degk} and a \emph{neighbour branch} rooted at the {\nbr}.
Within each branch, every model is derived from the root model by relaxing the retention semantics, strengthening the qualification rule, or both.
The following properties make these relationships precise.
Table~\ref{tab:core_taxonomy} summarises the classification.

\begin{table*}[t]
\small
\centering
\renewcommand{\arraystretch}{1.3}
\caption{Two branches of core models. $nb(v)$ denotes the neighbours of $v$;
$nb_g(v)$, and $nb_s(v)$ denote the neighbours qualified by the
support threshold $g$, and the interaction-strength threshold $s$, respectively.}
\label{tab:core_taxonomy}
\begin{tabular}{c||c|c|c}
\hline
\textbf{Model} & \textbf{Cohesion signal} & \textbf{Semantics} & \textbf{Relation} \\ \hline \hline

\multicolumn{4}{c}{\emph{Degree branch} (root: {\degk})} \\ \hline
{\degk}
& $deg(v)\ge k$
& strongly induced
& root \\ \hline

{\kt}
& $deg(v)\ge k$
& partially induced (fraction $t$)
& $\supseteq$ {\degk} \\ \hline

{\kq}
& $deg(v)\ge k$
& partially induced (min.\ size $q$)
& $\supseteq$ {\degk} (at $q{=}2$) \\ \hline \hline

\multicolumn{4}{c}{\emph{Neighbour branch} (root: {\nbr})} \\ \hline
{\nbr}
& $|nb(v)|\ge k$
& strongly induced
& root \\ \hline

{\kg}
& $|nb_g(v)|\ge k$
& partially induced
& $\supseteq$ {\nbr} (at $g{=}1$) \\ \hline

{\kgp}
&$|nb_g(v)| \ge k$
& partially induced (fraction $p$)
& $\subseteq$ {\kg} \\ \hline

{\ks}
& $|nb_s(v)|\ge k$
& partially induced
& $=$ {\kg} (at $c{=}0$, $s{=}g$) \\ \hline \hline

\multicolumn{4}{c}{\emph{Mixed branch}} \\ \hline
{\kd}
&
\begin{tabular}{c}
$|nb(v)|\ge k$, \\
$deg(v)\ge d$
\end{tabular}
& strongly induced
&
\begin{tabular}{c}
$\subseteq$ {\nbr} \\
$\subseteq$ deg-$d$-core
\end{tabular}
\\ \hline
\end{tabular}
\end{table*}

The first observation formalises why the two branches must be treated separately: their roots are incomparable.

\begin{observation}\label{o1}
For the same threshold value $k$, the {\degk} and the {\nbr} are incomparable in general.
Although both models use a threshold $k$, they apply it to different structural quantities that can vary independently.
\end{observation}
\begin{proof}
The two models apply their thresholds to different structural quantities.
In the {\degk}, a node is evaluated by its degree, namely the number of hyperedges in which it participates.
In the {\nbr}, a node is evaluated by the number of distinct neighbours with which it co-occurs.
These two quantities can vary independently, which explains why the two models form separate branches.

For example, a single hyperedge of cardinality $k+1$ gives every node $k$ neighbours but degree $1$.
Such nodes satisfy the neighbour requirement of the {\nbr}, but they do not satisfy the degree requirement of the {\degk} when $k \ge 2$.
Conversely, if many incident hyperedges overlap over a small set of nodes, a node may have large degree but only a few distinct neighbours.
Such a node may satisfy the degree requirement of the {\degk} while failing the neighbour requirement of the {\nbr}.
Hence, the degree- and neighbour-based roots capture different aspects of cohesiveness and should be treated as separate branches.
\end{proof}

\spara{The degree branch.}
Within the degree branch, the {\kt} and the {\kq} relax the strongly induced semantics of the {\degk} in two different currencies: the {\kt} requires each retained hyperedge to keep a \emph{relative} fraction $t$ of its members, whereas the {\kq} requires each retained hyperedge to keep an \emph{absolute} number $q$ of members.
The following properties and observations show that the relative relaxation ({\kt}) always enlarges the result, that the absolute relaxation ({\kq}) does so only at its weakest setting, and that the two relaxations are incomparable in general, although they may coincide under special parameter settings.

\begin{property}\label{p1}
For any degree threshold $k$ and fraction threshold $t \in [0,1]$, the {\degk} is contained in the {\kt}, i.e., $\mathcal{C}^{deg}_{k} \subseteq \mathcal{C}_{k,t}$.
They are equivalent when $t=1$.
\end{property}
\begin{proof}
The {\degk} is defined under the strongly induced semantics, in which only hyperedges fully contained in the selected node set are retained.
In contrast, the {\kt} adopts a partially induced semantics controlled by the fraction threshold $t$, retaining hyperedges whose remaining-node fraction is at least $t$.
Fully contained hyperedges are therefore included automatically, since their fraction is $1 \geq t$.
Hence, any node set satisfying the {\degk} degree constraint also satisfies the degree constraint of the {\kt}, implying $\mathcal{C}^{deg}_{k} \subseteq \mathcal{C}_{k,t}$.
When $t=1$, the fraction condition requires retained hyperedges to be fully contained in the selected node set, thereby recovering the strongly induced semantics.
Thus, the two models become equivalent.
\end{proof}

\begin{property}\label{p2}
For any degree threshold $k$, the {\degk} is contained in the {\kq} at $q=2$, i.e., $\mathcal{C}^{deg}_{k} \subseteq \mathcal{C}_{k,q{=}2}$, whereas for $q > 2$ the two models are incomparable in general.
\end{property}
\begin{proof}
The {\kq} changes the hyperedge-retention semantics of the {\degk} in two opposite directions at once.
It is more permissive in that it may retain a hyperedge as long as at least $q$ of its members survive, so a node may reach the degree threshold through partially retained hyperedges, which the strongly induced {\degk} never counts.
At the same time, it is more restrictive in that it discards every hyperedge whose cardinality is smaller than $q$, even when the hyperedge is fully contained in the selected node set. Hence, for $q > 2$, neither containment holds in general, as each effect can exclude nodes the other model retains.

At $q=2$, the restrictive effect vanishes, since every hyperedge contains at least two nodes by the definition of a hypergraph, and thus no fully contained hyperedge is discarded.
Let $S$ be the node set returned by the {\degk}.
Every node of $S$ belongs to at least $k$ hyperedges fully contained in $S$, and each such hyperedge keeps at least two members.
Hence $S$ satisfies both constraints of the {\kq} for $q=2$, i.e., $S \subseteq \mathcal{C}_{k,q{=}2}$.
Only the permissive effect remains, so the containment may be strict.
\end{proof}

\begin{observation}\label{o3}
For the same degree threshold $k$, the $(k,q)$-core and the $(k,t)$-hypercore are incomparable in general, although they may coincide under special parameter settings.
\end{observation}
\begin{proof}
The two models impose different hyperedge-retention requirements. For a hyperedge $e$, the $(k,t)$-hypercore requires at least $\max\{2,\lceil t|e|\rceil\}$ surviving nodes, whereas the $(k,q)$-core requires at least $q$ surviving nodes. Since the former depends on the original cardinality $|e|$ while the latter is fixed, either condition can be more restrictive when hyperedges have different cardinalities. Therefore, neither model contains the other in general. Special parameter settings may nevertheless coincide; for example, $t=0$ and $q=2$ impose the same minimum retention requirement.
\end{proof}

\spara{The neighbour branch.}
Within the neighbour branch, models refine the root {\nbr} by changing what it means for a node to have qualified neighbours.
The {\nbr} counts all distinct neighbours that co-occur with a node in at least one hyperedge, whereas the {\kg} counts only neighbours whose pairwise support is at least $g$.
The {\kgp} further adds a fraction constraint $p$ to avoid retaining hyperedges that survive only as small remnants after node peeling, and the {\ks} replaces the hard support count with an interaction-strength threshold.
Thus, the branch progressively moves from simple neighbour counting to more selective notions of repeated or strong co-occurrence.
At the same time, several models also adopt partially induced semantics, so their relations to the root are not simple strengthening relations.
The following observations show how these qualification and retention semantics interact.

\begin{property}\label{p3}
For any neighbour threshold $k$, the {\nbr} is contained in the {\kg} at $g=1$, i.e., $\mathcal{C}^{nbr}_{k} \subseteq \mathcal{C}_{k,g{=}1}$, whereas for $g > 1$ the two models are incomparable in general.
\end{property}
\begin{proof}
As noted above, the {\kg} modifies the {\nbr} in two opposite directions at once: it strengthens the qualification rule, since a neighbour counts only if the pair co-occurs in at least $g$ hyperedges, and it relaxes the retention semantics, since hyperedges shrink to their surviving members instead of being dropped.
Consequently, for $g > 1$, neither containment holds in general.
For example, on a hypergraph where every node pair co-occurs exactly once, the {\kg} is empty, whereas the {\nbr} may retain the entire node set.
Conversely, under the partially induced semantics of the {\kg}, a node may retain sufficiently many qualified neighbours through hyperedges that have lost low-degree members, while the same node is peeled from the {\nbr} because those hyperedges are discarded under the strongly induced semantics.

At $g=1$, the strengthening vanishes, since co-occurring in at least one hyperedge is exactly what makes two nodes neighbours.
Let $S$ be the node set returned by the {\nbr}.
Every node of $S$ has at least $k$ neighbours through hyperedges fully contained in $S$.
Each of these hyperedges also survives in the {\kg}, since a fully contained hyperedge is unaffected by the partially induced semantics.
Hence every such neighbour pair still co-occurs in at least one hyperedge, i.e., it is $1$-qualified, and $S$ satisfies the {\kg} constraints with $g=1$, i.e., $S \subseteq \mathcal{C}_{k,g{=}1}$.
If the {\kg} were instead defined under the strongly induced semantics, the two models would coincide at $g=1$.
\end{proof}

The remaining two members of the neighbour branch refine the {\kg} itself rather than the root: the {\kgp} restricts which hyperedges may support a $g$-neighbour relationship, and the {\ks} generalises how co-occurrences are counted.

\begin{property}\label{p4}
For any parameters $k$, $g$, and $p$, the {\kgp} is contained in the {\kg}, i.e., $\mathcal{C}_{k,g,p} \subseteq \mathcal{C}_{k,g}$.
In particular, when $p=0$, the two models are equivalent under the same partially induced semantics.
\end{property}
\begin{proof}
The {\kgp} refines the {\kg} by requiring that $g$-neighbour relationships be supported only through hyperedges whose retained fraction is at least $p$.
This additional fraction constraint can only remove hyperedges that support $g$-neighbour relationships and hence can only reduce the set of qualified $g$-neighbours.
Therefore, every node set satisfying the {\kgp} constraints also satisfies the {\kg} constraints, and $\mathcal{C}_{k,g,p} \subseteq \mathcal{C}_{k,g}$.
The case $p|e|\le 1$ does not introduce weaker hyperedge retention, because the partially induced semantics still requires at least two surviving nodes in each retained hyperedge.
When $p=0$, the fraction constraint does not exclude any retained hyperedge under the same partially induced semantics, and the two models coincide.
\end{proof}

\begin{property}\label{p5}
When the decaying factor $c = 0$ and the interaction-strength threshold $s$ is set equal to the support threshold $g$, the {\ks} is equivalent to the {\kg}.
\end{property}
\begin{proof}
By definition, the decayed co-strength between two nodes $u$ and $v$ is
\[\DCS(u,v,c) = \sum_{e \in \mathcal{E}(u,v)} \frac{1}{|e|^{c}}.\]
When $c=0$, each co-occurring hyperedge contributes $1$ to the summation, and thus
\[\DCS(u,v,0) = |\mathcal{E}(u,v)|.\]
This is exactly the support value used in the {\kg}.
Therefore, if $s=g$, the set of $s$-neighbours in the {\ks} is identical to the set of $g$-neighbours in the {\kg}, and the two models return the same maximal node set.
\end{proof}

\spara{Across the two branches.}
Between models of different branches, no containment relation generally holds: the two branches threshold structural quantities that can vary independently (Observation~\ref{o1}).
The one exception is the {\kd}, which simultaneously constrains both cohesion signals by imposing a neighbour threshold together with an additional degree threshold, thereby connecting the two branches.
The following two properties relate it to the roots of both branches.

\begin{property}\label{p6}
For neighbour threshold $k \geq 1$ and degree threshold $d$, the {\kd} is contained in the {\nbr}, i.e., $\mathcal{C}_{k,d} \subseteq \mathcal{C}^{nbr}_{k}$.
In particular, when $d=1$, the two models are equivalent.
\end{property}
\begin{proof}
The {\kd} imposes the same neighbour constraint as the {\nbr}, together with an additional degree constraint $d$.
Hence, every node set satisfying the {\kd} constraints also satisfies the {\nbr} constraints, and thus $\mathcal{C}_{k,d} \subseteq \mathcal{C}^{nbr}_{k}$.
When $d=1$, the degree constraint is redundant for any node satisfying the neighbour constraint with $k \geq 1$, because having at least one neighbour implies participation in at least one hyperedge.
Therefore, the two models become equivalent.
\end{proof}

\begin{property}\label{p7}
For neighbour threshold $k$ and degree threshold $d \geq 1$, the {\kd} is contained in the deg-$d$-core, i.e., $\mathcal{C}_{k,d} \subseteq \mathcal{C}^{deg}_{d}$.
In particular, when $k=1$, the two models are equivalent.
\end{property}
\begin{proof}
The {\kd} imposes the same degree constraint as the deg-$d$-core, together with an additional neighbour constraint $k$.
Hence, every node set satisfying the {\kd} constraints also satisfies the deg-$d$-core constraint, and thus $\mathcal{C}_{k,d} \subseteq \mathcal{C}^{deg}_{d}$.
When $k=1$, the neighbour constraint is redundant for any node satisfying the degree constraint with $d \geq 1$, because every hyperedge contains at least two nodes, so participation in at least one hyperedge implies having at least one neighbour.
Therefore, the two models become equivalent.
\end{proof}

Together, Properties~\ref{p6} and~\ref{p7} yield $\mathcal{C}_{k,d} \subseteq \mathcal{C}^{nbr}_{k} \cap \mathcal{C}^{deg}_{d}$, formalising this connecting role: the {\kd} is the model whose output is formally comparable to both branches.
This is also why our experiments evaluate the two parameters of the {\kd} in complementary ways (Section~\ref{sec:exp_setup}): varying $d$ while fixing $k$ examines the degree constraint, whereas varying $k$ while fixing $d$ examines the neighbour constraint.

Independently of these containment relations, all core models share a monotonicity property that underlies our evaluation under increasingly restrictive threshold settings.

\begin{property}\label{p8}
For every core model, the returned node set is monotonically non-increasing in each of its thresholds: raising any one threshold among $k$, $d$, $q$, $t$, $g$, $p$, and $s$ while fixing the others yields a result contained in the original one.
\end{property}
\begin{proof}
Each core model returns the maximal node set (together with its retained hyperedges) satisfying per-element constraints, and each constraint is monotone in its threshold: a node or hyperedge satisfying a constraint at a stricter threshold also satisfies it at a looser one.
Consequently, any feasible solution under the stricter threshold is feasible under the looser threshold, and the maximality of the solution implies the containment.
\end{proof}

\spara{Truss-based models.}
Among the truss-based models, each framework defines cohesiveness from a distinct structural unit.
The {\kabts} evaluates node-pair strength through $(\alpha,\beta)$-triangles satisfying intersection and union thresholds, while the {\kkts} distinguishes inner- and outer-supports within and across hyperedges.
In contrast, the {\kts} is hyperedge-centric and measures support by counting hyper-triangles composed of three pairwise-overlapping hyperedges with an empty common intersection.
Because these models differ in their analytical units, support definitions, and pruning conditions, a general containment hierarchy among them is not available, and we compare them empirically in terms of their output behaviour and computational cost rather than treating them as refinements of a single truss model.
Nevertheless, each of the two node-centric truss models is contained in a core model of the matching branch: the {\kkts} in a {\kq}, since its inner condition reduces to a cardinality threshold, and the {\kabts} in a {\kg}, since its intersection condition is a co-occurrence requirement.

\begin{property}\label{p9}
For any inner-support threshold $k_{in}$ and outer-support threshold $k_{out}$, the node set of the {\kkts} is contained in that of the {\kq} with degree threshold $k=1$ and cardinality threshold $q=k_{in}+2$, i.e., $V(\mathcal{T}_{k_{in},k_{out}}) \subseteq V(\mathcal{C}_{1,\,q=k_{in}+2})$.
\end{property}

\begin{proof}
The inner-support of a pair is determined by the cardinality of its retained hyperedge: $\mathcal{S}_{in}(e,u,v)=|e|-2$.
Every node $w\in e\setminus\{u,v\}$ forms an inner-triangle with $(u,v)$, and every inner-triangle of $e(u,v)$ has its third node in $e$.
Thus, $\mathcal{S}_{in}(e,u,v)\ge k_{in}$ if and only if $|e|\ge k_{in}+2$, so every retained hyperedge of the {\kkts} has at least $k_{in}+2$ nodes.

Let $S=V(\mathcal{T}_{k_{in},k_{out}})$.
Every node in $S$ belongs to a retained restricted hyperedge with at least $k_{in}+2$ nodes.
Hence, under the {\kq} semantics with $V'=S$ and $q=k_{in}+2$, every node in $S$ belongs to at least one retained hyperedge and therefore has degree at least $1$.
Thus, $S$ is a feasible node set for the {\kq}, and its maximality yields $S\subseteq V(\mathcal{C}_{1,\,q=k_{in}+2})$.
\end{proof}

\begin{property}\label{p10}
For any support threshold $k\ge 1$, intersection threshold $\alpha\ge 1$, and union threshold $\beta$, the node set of the {\kabts} is contained in that of the {\kg} with neighbour threshold $k+1$ and support threshold $g=\alpha$, i.e., $V(\mathcal{T}_{k,\alpha,\beta})\subseteq V(\mathcal{C}_{k{+}1,g{=}\alpha})$.
\end{property}

\begin{proof}
Let $P_k$ be the maximal node-pair set defining $\mathcal{T}_{k,\alpha,\beta}$, and let $U=V(\mathcal{T}_{k,\alpha,\beta})=\bigcup_{\{u,v\}\in P_k}\{u,v\}$.
Fix any node $x\in U$.
By the construction of $U$, there exists a node $y\in U$ such that $\{x,y\}\in P_k$.
Since every pair in $P_k$ has $(\alpha,\beta)$-support at least $k$, there exist $k$ distinct valid $(\alpha,\beta)$-triangles $\{x,y,w_1\},\ldots,\{x,y,w_k\}$ whose three constituent pairs all belong to $P_k$.
Because the support counts distinct node-triangles, the nodes $w_1,\ldots,w_k$ are pairwise distinct and differ from $x$ and $y$.
For each $i$, the intersection condition gives $\left|\mathcal{E}_U(x,y)\cap\mathcal{E}_U(y,w_i)\cap\mathcal{E}_U(w_i,x)\right|\ge\alpha$, where $\mathcal{E}_U(a,b)$ denotes the hyperedges restricted to $U$ that contain both $a$ and $b$.
Consequently, $y,w_1,\ldots,w_k$ are $k+1$ distinct $g$-neighbours of $x$ where $g=\alpha$.
Thus, every node in $U$ satisfies the {\kg} constraint with neighbour threshold $k+1$ and support threshold $g=\alpha$.
Therefore, $U$ is a feasible node set for the {\kg}, and its maximality yields $U\subseteq V(\mathcal{C}_{k{+}1,g{=}\alpha})$.
\end{proof}

\section{Experiments}\label{sec:experiments}
This section empirically compares the selected cohesive models under a common experimental setting. We examine their computational scalability, sensitivity to model parameters, and the structural characteristics of the subhypergraphs they return.

The source code and experimental scripts used in this study are
publicly available at \url{https://anonymous.4open.science/r/cohesive_subgraph_survey}.

\subsection{Experimental Setup}\label{sec:exp_setup}

All experiments are conducted on a single machine equipped with an Intel Xeon Gold 6248R CPU (3.00GHz) and 512GB memory.
 We set a time limit of 48 hours for each experiment.
We first describe the model parameter settings, the synthetic hypergraph generator, and the real-world datasets, and then present the evaluation questions (\textbf{EQ}s) used to organise the experiments.

\begin{table}[t]
\small
\centering
\renewcommand{\arraystretch}{1.3}
\setlength{\tabcolsep}{4pt}

\caption{Parameter settings of each model
($x_1,x_2,x_3,x_4$)}
\label{tab:param}

\begin{tabular}{l|l}
\hline
\textbf{Model} &
\textbf{Settings $(x_1,x_2,x_3,x_4)$} \\
\hline\hline

{\degk}
& $2,4,6,8$ \\ \hline

{\nbr}
& $2,4,6,8$ \\ \hline

{\kd} (varying $k$)
& $(2,4),(4,4),(6,4),(8,4)$ \\ \hline

{\kd} (varying $d$)
& $(4,2),(4,4),(4,6),(4,8)$ \\ \hline

{\kt}
& $(4,0.2),(4,0.4),(4,0.6),(4,0.8)$ \\ \hline

{\kq}
& $(4,2),(4,4),(4,6),(4,8)$ \\ \hline

{\kg}
& $(4,2),(4,4),(4,6),(4,8)$ \\ \hline

{\kgp}
& $(4,4,0.2),(4,4,0.4),(4,4,0.6),(4,4,0.8)$ \\ \hline

{\ks}
& $(4,0.2),(4,0.4),(4,0.6),(4,0.8)$ \\ \hline

{\kabts}
& $(3,2,3),(3,4,5),(3,6,7),(3,8,9)$ \\ \hline

{\kkts}
& $(2,2),(2,4),(2,6),(2,8)$ \\ \hline

{\kts}
& $4,6,8,10$ \\ \hline

\end{tabular}
\end{table}

\spara{Model parameters.}
Parameter sensitivity is central to understanding hypergraph cohesive models, as their thresholds govern both the structural characteristics and the extent of the discovered subhypergraphs. We therefore adopt a systematic parameter-sweep protocol with model-specific configurations to examine how the structural properties of the outputs and computational costs respond to increasingly restrictive cohesion requirements.
Each model is evaluated under four parameter settings ($x_1,x_2,x_3,x_4$), summarised in Table~\ref{tab:param}.
Since the models use heterogeneous parameters, the four settings are defined separately for each model. For single-threshold models ({\degk}, {\nbr}, and {\kts}), we increase the threshold over four levels. For multi-parameter models, we fix the common node-side threshold when applicable and vary the parameter that characterises the model-specific cohesion condition; for {\kabts}, $\alpha$ and $\beta$ are increased jointly, whereas for {\kkts}, $k_{in}$ is fixed and $k_{out}$ is varied.
Within each model, $x_1$ through $x_4$ represent increasingly restrictive threshold settings along the parameter axis being varied. However, the settings do not define matched levels of cohesiveness or strictness across different models; cross-model comparisons are therefore used to characterise differences in empirical behaviour rather than to compare equivalent parameter severity.
For the {\kd}, which imposes both a neighbour threshold $k$ and a degree threshold $d$, we consider two complementary sequences: varying $k$ while fixing $d=4$, and varying $d$ while fixing $k=4$. These settings enable parameter-matched comparisons between $\mathcal{C}_{k,4}$ and the {\nbr} at the same $k$, and between $\mathcal{C}_{4,d}$ and the deg-$d$-core at the same $d$, as established in Properties~\ref{p6} and~\ref{p7}. For the {\ks}, we fix the decaying factor to $c=1$ throughout the experiments.

\begin{table}[t]
\small
\centering
\renewcommand{\arraystretch}{1.3}
\caption{Synthetic datasets for \textbf{EQ1}}
\label{tab:synth}
\begin{tabular}{c||c|c}
\hline
\textbf{Parameter} & \textbf{Values} & \textbf{Default} \\
\hline \hline
$\xi$ (mixing level)
& $0.1,\ 0.2,\ 0.3,\ 0.4$ & $0.2$ \\ \hline
$D$ (max.\ degree)
& $1,000,\ 2,000,\ 3,000,\ 4,000$ & $4,000$ \\ \hline
$\alpha$ (cardinality exp.)
& $1.4,\ 1.6,\ 1.8,\ 2.0$ & $2.0$ \\ \hline
\end{tabular}
\end{table}

\spara{Synthetic datasets.}
We generate synthetic hypergraphs using the H-ABCD generator~\cite{kaminski2023hypergraph}, which produces hypergraphs with power-law degree and community-size distributions and a controllable community mixing level. Our base configuration is: $n=40,000$ nodes; degree exponent $\gamma=2.1$ with minimum degree $\delta=2$ and maximum degree $D=4,000$; community-size exponent $\beta=1.5$ with community sizes in $[50,\lfloor n^{0.75}\rfloor]$; mixing level $\xi=0.2$; and hyperedge cardinalities in $[2,40]$ drawn proportionally to $c^{-\alpha}$ with $\alpha=2.0$. The evaluation questions use this base configuration as a reference: \textbf{EQ1} perturbs one generator parameter at a time, as summarised in Table~\ref{tab:synth}; \textbf{EQ3} uses the base configuration without modification to check parameter sensitivity; and \textbf{EQ4} varies the number of nodes $n$ to evaluate scalability.

\begin{table*}[t]
\small
\centering
\renewcommand{\arraystretch}{1.1}
\caption{Statistics of real-world hypergraphs.}
\label{tab:data}
\begin{tabular}{l||r|r|r|r|r|r}
\hline
\textbf{Dataset}
& $\boldsymbol{|V|}$
& $\boldsymbol{|E|}$
& $\boldsymbol{|e^*|}$
& $\boldsymbol{\mathcal{B}}$
& $\boldsymbol{\overline{|nb|}}$
& $\boldsymbol{\overline{deg}}$ \\
\hline \hline

Contact~\cite{nbrkcore}
& $242$ & $12,704$ & $5$
& $30,729$ & $68.74$ & $126.98$ \\ \hline

House Bills~\cite{chodrow2021hypergraph,Fowler-2006-connecting,Fowler-2006-cosponsorship}
& $1,494$ & $60,987$ & $399$
& $1,248,666$ & $664.10$ & $835.79$ \\ \hline

Congress~\cite{nbrkcore}
& $1,718$ & $83,105$ & $25$
& $732,300$ & $494.68$ & $426.25$ \\ \hline

Enron~\cite{nbrkcore}
& $4,423$ & $5,734$ & $25$
& $30,106$ & $25.35$ & $6.81$ \\ \hline

Meetup~\cite{nbrkcore}
& $24,115$ & $11,027$ & $96$
& $113,588$ & $65.27$ & $4.71$ \\ \hline

Kosarak~\cite{Benson2018subset}
& $41,270$ & $990,002$ & $2,497$
& $8,018,988$ & $1,604.18$ & $194.31$ \\ \hline

Instacart~\cite{Benson2018subset}
& $49,677$ & $3,346,083$ & $145$
& $33,819,106$ & $1,805.73$ & $680.78$ \\ \hline

Walmart~\cite{Amburg2020categorical}
& $88,860$ & $69,906$ & $25$
& $460,630$ & $46.77$ & $5.18$ \\ \hline

Gowalla~\cite{cho2011friendship}
& $107,092$ & $1,280,969$ & $2,631$
& $3,981,334$ & $916.20$ & $37.18$ \\ \hline

Amazon~\cite{ni2019justifying}
& $2,268,231$ & $4,285,363$ & $9,350$
& $73,141,425$ & $2,673.81$ & $32.25$ \\ \hline

AMiner~\cite{nbrkcore}
& $27,850,748$ & $17,120,546$ & $611$
& $64,555,978$ & $8.39$ & $2.32$ \\ \hline

\end{tabular}
\end{table*}

\spara{Real-world datasets.}
Table~\ref{tab:data} summarises the real-world hypergraphs used in \textbf{EQ2}, spanning five orders of magnitude in size (from hundreds to tens of millions of nodes) and diverse domains, including face-to-face contacts (Contact), legislative co-sponsorship (House Bills, Congress), e-mail communication (Enron), social event participation (Meetup), market baskets and click streams (Walmart, Kosarak, Instacart), location check-ins (Gowalla), product reviews (Amazon), and co-authorship (AMiner).
We report only runs that complete within the memory and time limits.

\spara{Evaluation questions.}
Our experiments address four evaluation questions:
\begin{itemize}[leftmargin=*]
    \item \textbf{EQ1. Behaviour on Synthetic Hypergraphs.} How do the output behaviours of the models change when the structural characteristics of the input hypergraph are controlled?

    \item \textbf{EQ2. Behaviour on Real-world Hypergraphs.} What structural characteristics and parameter responses do the models exhibit on real-world hypergraphs?

    \item \textbf{EQ3. Runtime Sensitivity to Parameter Settings.} How sensitive is the running time of each model to its parameter setting?

    \item \textbf{EQ4. Scaling with Input Size.} How do the running time and peak memory usage of each model change as the number of nodes increases?

\end{itemize}

\subsection{Evaluation Measures}\label{sec:measures}

For \textbf{EQ1} and \textbf{EQ2}, we report the \textit{structural characteristics} described below.
These quantities indicate different properties of the resulting structures, and neither larger nor smaller values necessarily imply better performance.
Throughout, $H=(V',E')$ denotes the subhypergraph returned by a model, and $G=(V,E)$ denotes the original input hypergraph.
Each measure is computed on the subhypergraph returned under each model's output semantics (Section~\ref{sec:model}). Thus, differences may reflect not only the cohesion condition but also whether the model uses strongly induced, partially induced, node-pair-induced, edge-wise restricted, or hyperedge-induced semantics.

\subsubsection{Size and Structure}
These measures characterise the size and structure of the extracted subhypergraph.

\spara{Number of nodes ($|V'|$).}
The number of surviving nodes in the extracted subhypergraph.
It quantifies node retention under each model and parameter setting.

\spara{Average cardinality.}
The average cardinality is the mean size of the hyperedges in the returned subhypergraph, $\frac{1}{|E'|}\sum_{e\in E'}|e|$.
Compared with the average cardinality of $G$, this measure characterises the sizes of the hyperedges retained or produced by the model.
Because the models use different hyperedge-retention semantics, differences in average cardinality may arise from both hyperedge selection and the restriction of original hyperedges, even when the returned node sets are similar.

\subsubsection{Density and Cohesiveness}
These measures quantify how densely and cohesively the nodes and hyperedges are connected within the extracted subhypergraph.

\spara{Density ratio.}
The density of $H$ relative to that of the original hypergraph, $\frac{|E'|/|V'|}{|E|/|V|}$, where density is defined as the number of hyperedges per node.
Values greater than $1$ indicate that the extracted subhypergraph is denser than the input; this normalisation makes the measure comparable across datasets of different scales.

\spara{Average support.}
For each co-occurring node pair $(u,v)$, its support is the number of hyperedges of $H$ containing both $u$ and $v$; we average it over all co-occurring pairs.

\spara{Average degree.}
The mean number of retained hyperedges incident to a surviving node, $\frac{1}{|V'|}\sum_{v\in V'}deg(v)$.
Unlike the density ratio, which treats each retained hyperedge as a single unit, the average degree measures the intensity of node-hyperedge participation and reflects the cardinalities of the retained hyperedges.

\spara{Average number of neighbours.}
The mean number of distinct nodes that a node co-occurs with (i.e., shares at least one hyperedge with), $\frac{1}{|V'|}\sum_{v\in V'}|nb(v)|$.
This captures the breadth of each node's direct interactions in the extracted subhypergraph.

\begin{figure*}[t]
\centering
\includegraphics[width=\linewidth]{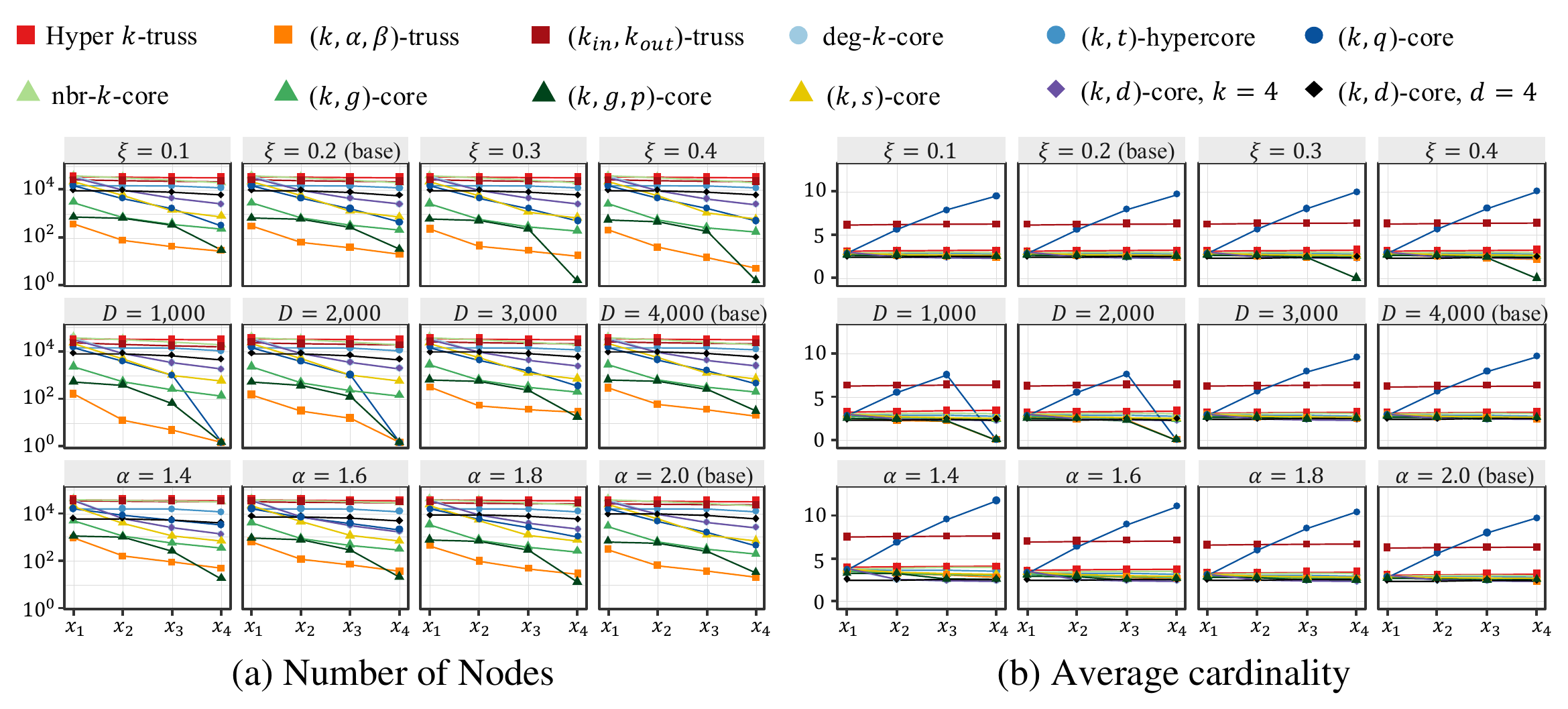}
\Description{Line plots of the number of nodes and the average cardinality for each model over settings x1 to x4, for varying mixing level, maximum degree, and cardinality exponent.}
\caption{Results on the synthetic hypergraphs -- \# of Nodes and Average cardinality.}
\label{fig:eq1_node_card}

\vspace{\floatsep}
\nextfloat
\begin{subfigure}[b]{0.49\linewidth}
    \centering
    \includegraphics[width=\linewidth]{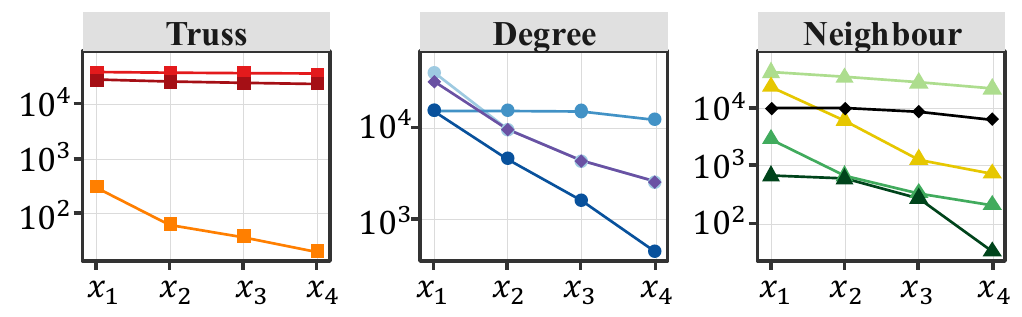}
    \caption{Number of Nodes}
    \label{fig:eq1_base_num_nodes}
\end{subfigure}
\hfill
\begin{subfigure}[b]{0.49\linewidth}
    \centering
    \includegraphics[width=\linewidth]{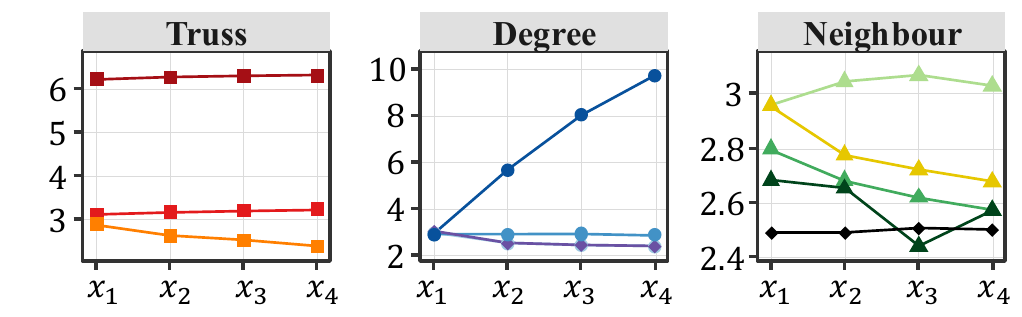}
    \caption{Average cardinality}
    \label{fig:eq1_base_avg_cardinality}
\end{subfigure}
\Description{Line plots of the number of nodes and the average cardinality under the base configuration, grouped into truss, degree, and neighbour models.}
\caption{Results on the synthetic hypergraphs under the base configuration -- \# of Nodes and Average cardinality.}
\label{fig:eq1_base_node_card}
\end{figure*}

\subsection{Experimental Results}

We evaluate all models under all four settings $x_1$--$x_4$ on (i) the ten synthetic hypergraphs obtained from the one-factor variations of $\xi$, $D$, and $\alpha$ in Table~\ref{tab:synth}, and (ii) the real-world datasets of Table~\ref{tab:data}, using the structural measures defined in Section~\ref{sec:measures}.

\subsubsection{\texorpdfstring{\textbf{EQ1}}{EQ1}. Behaviour on Synthetic Hypergraphs}

\begin{figure*}[t]
\centering
\includegraphics[width=\linewidth]{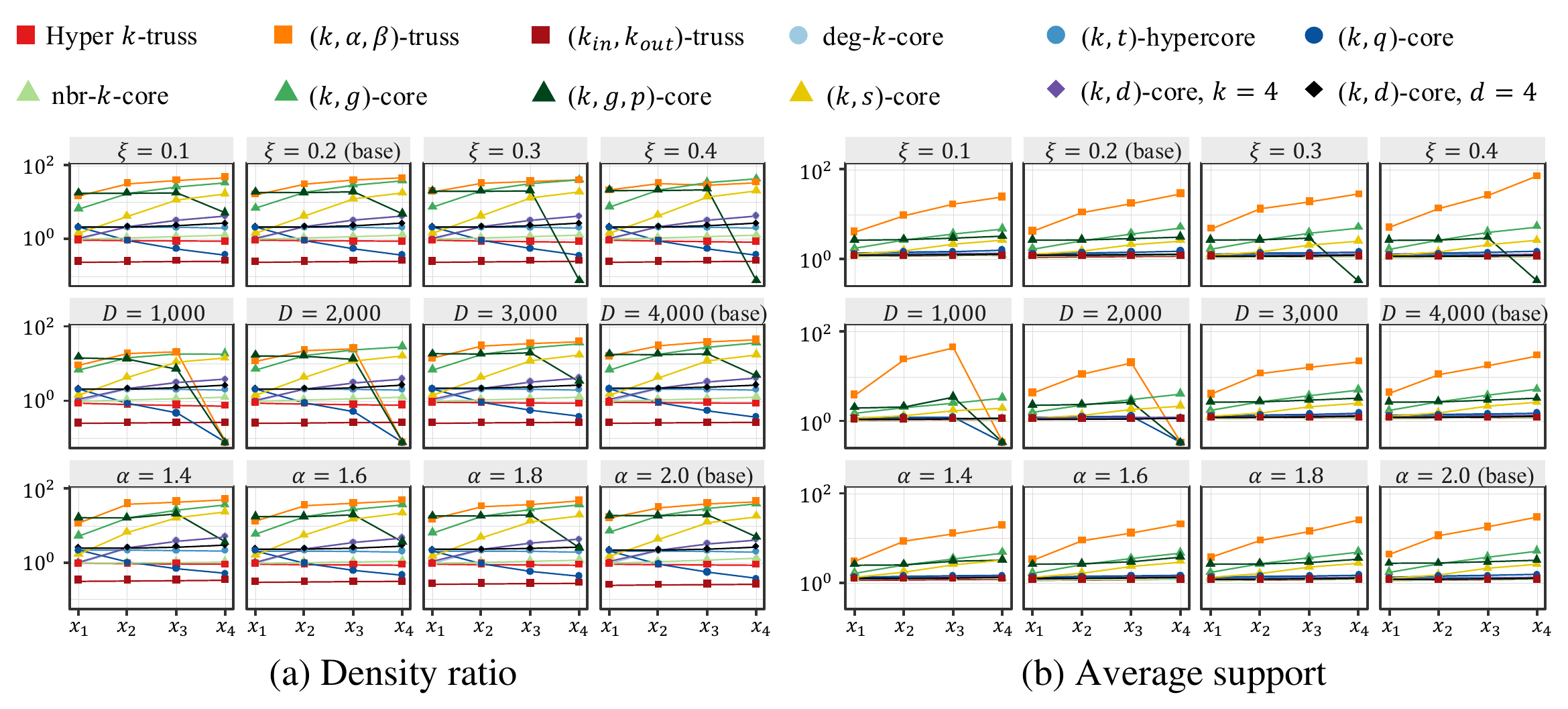}
\Description{Line plots of the density ratio and the average support for each model over settings x1 to x4, for varying mixing level, maximum degree, and cardinality exponent.}
\caption{Results on the synthetic hypergraphs -- Density ratio and Average support.}
\label{fig:eq1_density_support}

\vspace{\floatsep}
\nextfloat
\begin{subfigure}[b]{0.49\linewidth}
    \centering
    \includegraphics[width=\linewidth]{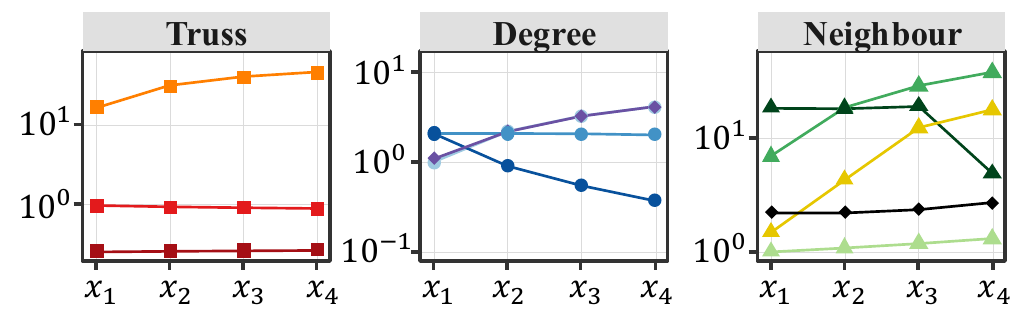}
    \caption{Density ratio}
    \label{fig:eq1_base_density_ratio}
\end{subfigure}
\hfill
\begin{subfigure}[b]{0.49\linewidth}
    \centering
    \includegraphics[width=\linewidth]{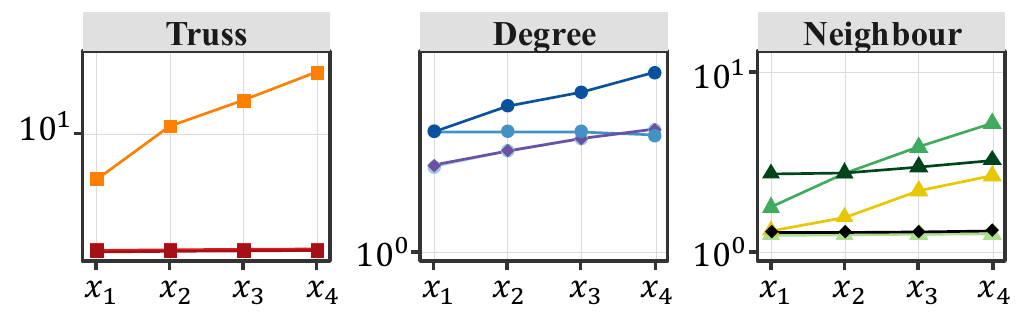}
    \caption{Average support}
    \label{fig:eq1_base_avg_support}
\end{subfigure}
\Description{Line plots of the density ratio and the average support under the base configuration, grouped into truss, degree, and neighbour models.}
\caption{Results on the synthetic hypergraph under the base configuration -- Density ratio and Average support.}
\label{fig:eq1_base_density_support}
\end{figure*}

\begin{figure*}[t]
\centering
\includegraphics[width=\linewidth]{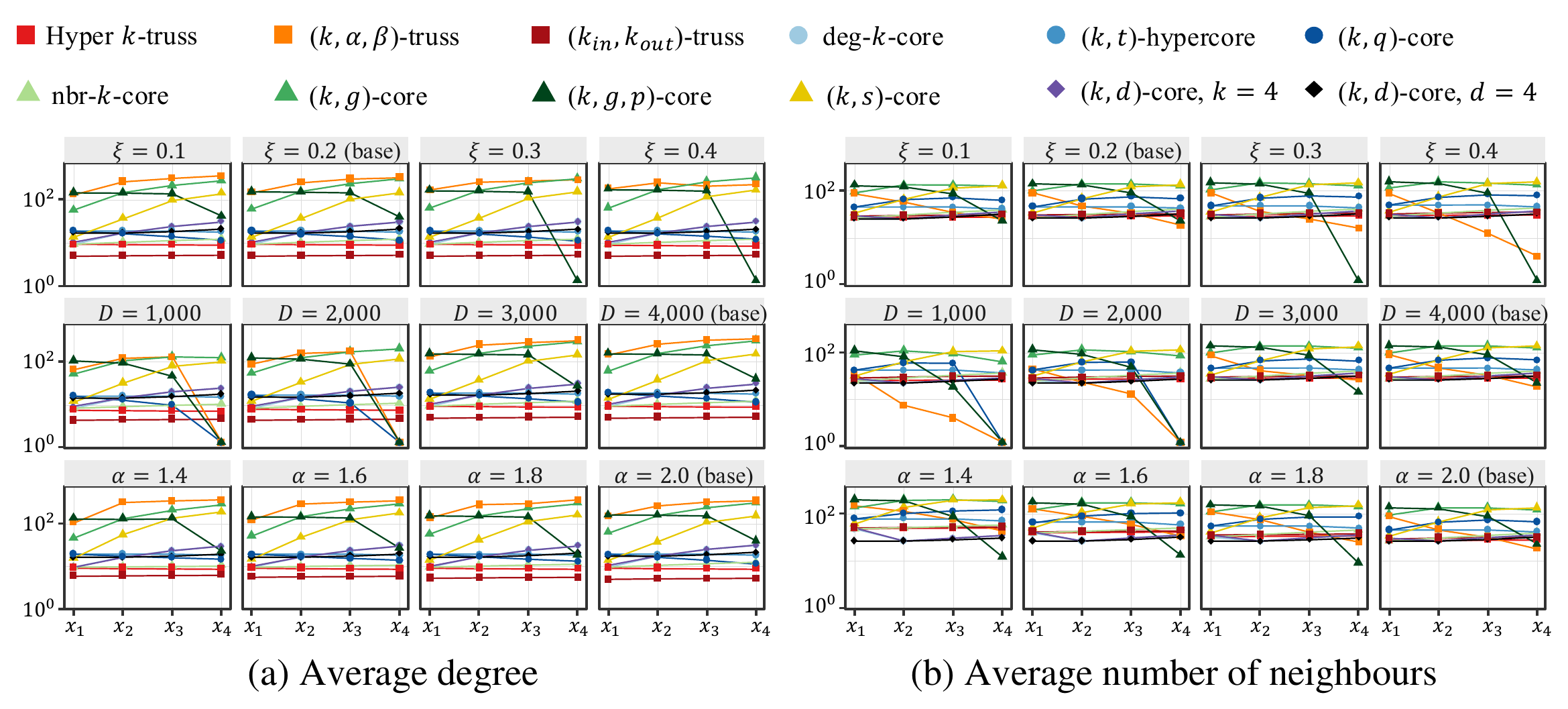}
\Description{Line plots of the average degree and the average number of neighbours for each model over settings x1 to x4, for varying mixing level, maximum degree, and cardinality exponent.}
\caption{Results on the synthetic hypergraphs -- Average degree and Average number of neighbours.}
\label{fig:eq1_degree_nbr}

\vspace{\floatsep}
\nextfloat
\begin{subfigure}[b]{0.49\linewidth}
    \centering
    \includegraphics[width=\linewidth]{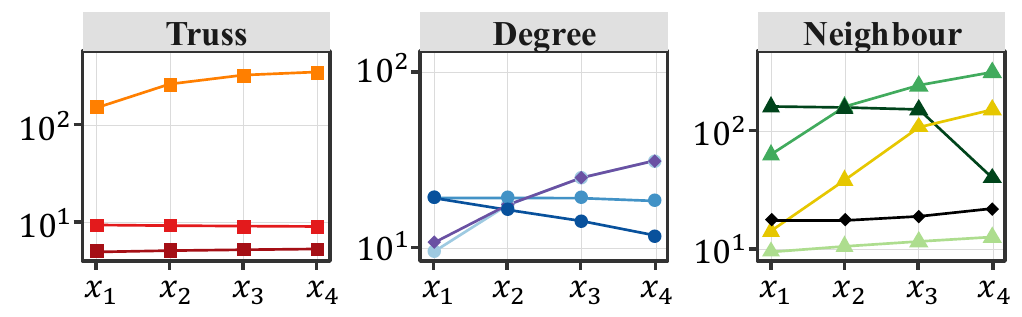}
    \caption{Average degree}
    \label{fig:eq1_base_avg_degree}
\end{subfigure}
\hfill
\begin{subfigure}[b]{0.49\linewidth}
    \centering
    \includegraphics[width=\linewidth]{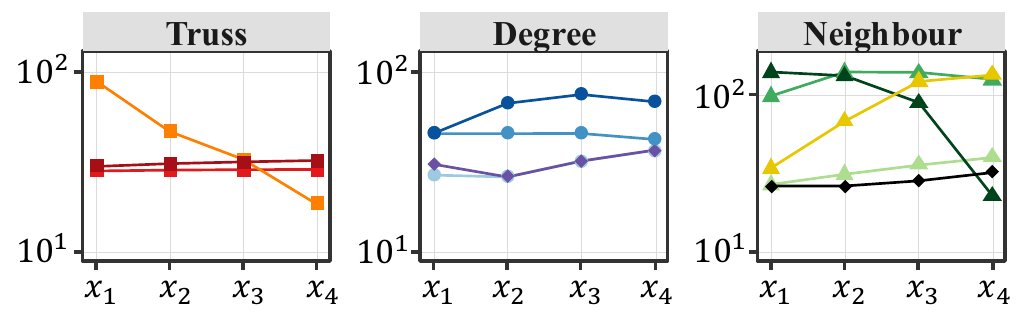}
    \caption{Average number of neighbours}
    \label{fig:eq1_base_avg_num_neighbours}
\end{subfigure}
\Description{Line plots of the average degree and the average number of neighbours under the base configuration, grouped into truss, degree, and neighbour models.}
\caption{Results on the synthetic hypergraphs under the base configuration -- Average degree and Average number of neighbours.}
\label{fig:eq1_base_degree_nbr}
\end{figure*}

We examine how the models respond to controlled changes in the structural characteristics of synthetic hypergraphs. Figures~\ref{fig:eq1_node_card}, \ref{fig:eq1_density_support}, and \ref{fig:eq1_degree_nbr} report the results when one generator parameter is varied at a time, while Figures~\ref{fig:eq1_base_node_card}, \ref{fig:eq1_base_density_support}, and \ref{fig:eq1_base_degree_nbr} provide direct comparisons under the base configuration. We use the former to examine sensitivity to input structure and the latter to compare model behaviour and relate the empirical results to the model semantics discussed in Sections~\ref{sec:model} and~\ref{sec:model_relation}.

\spara{Number of nodes.}
Figure~\ref{fig:eq1_node_card} reports the number of nodes retained by each model. Under the tested settings, the {\kabts} generally returns the smallest node sets, whereas the basic degree- and neighbour-based models retain relatively large portions of the input hypergraph. As the mixing level $\xi$ increases, {\degk}, {\nbr}, and {\kd} remain largely stable, while {\kg}, {\kgp}, {\ks}, and {\kabts} retain fewer nodes, consistent with repeated pairwise interactions becoming less concentrated as interactions are increasingly mixed across communities. Changes in $\alpha$ produce a different pattern. A smaller $\alpha$ generates larger hyperedges and increases node retention for {\kabts}, {\kq}, and {\kkts}; for {\kq} and {\kkts}, this behaviour is consistent with their explicit or implicit cardinality requirements, whereas larger hyperedges also provide more co-occurring pairs and candidate node triples for {\kabts}. In contrast, {\degk} and {\kd} retain fewer nodes as hyperedges become larger, consistent with the greater fragility of large hyperedges under strongly induced semantics. Reducing $D$ suppresses the high-degree tail and leads to particularly sharp reductions for {\kabts}, {\kgp}, and {\kq} at $D\leq 2,000$, indicating that their outputs under these settings are sensitive to high-degree nodes. Empty outputs occur only at $x_4$ for a subset of the tested generator configurations.

Figure~\ref{fig:eq1_base_num_nodes} provides a closer view of the within-model threshold response and several parameter-matched relations from Section~\ref{sec:model_relation}. The node counts of the core models are non-increasing from $x_1$ to $x_4$, consistent with Property~\ref{p8}. For the {\kd}, the settings permit pointwise comparisons of $\mathcal{C}_{k,4}$ with the {\nbr} at the same $k$ and of $\mathcal{C}_{4,d}$ with the deg-$d$-core at the same $d$; their node-count orderings satisfy the inequalities implied by Properties~\ref{p6} and~\ref{p7}. Other relations require comparisons across different $x_i$ positions. In particular, Property~\ref{p1} implies $|\mathcal{C}^{deg}_{4}|\leq|\mathcal{C}_{4,t}|$ for every tested $t$, Property~\ref{p2} implies $|\mathcal{C}^{deg}_{4}|\leq|\mathcal{C}_{4,q=2}|$, and Property~\ref{p4} implies $|\mathcal{C}_{4,4,p}|\leq|\mathcal{C}_{4,4}|$ for every tested $p$. The {\kabts} and {\kg} settings are also directly aligned with Property~\ref{p10}, and their node counts satisfy the corresponding ordering $|V(\mathcal{T}_{3,\alpha,\beta})|\leq|V(\mathcal{C}_{4,g=\alpha})|$. At the larger tested values of $d$, $\mathcal{C}_{4,d}$ and the corresponding deg-$d$-core have identical node counts on the base instance, suggesting that the fixed neighbour constraint $k=4$ becomes non-binding in these particular parameter regimes rather than establishing a general equivalence. Similarly, the node count of {\kgp} approaches that of $\mathcal{C}_{4,4}$ as $p$ decreases, consistent with their equivalence at $p=0$.

\spara{Average cardinality.}
Figure~\ref{fig:eq1_node_card} reports the average cardinality of the returned hyperedges. Among the generator parameters, $\alpha$ has the clearest effect because decreasing $\alpha$ increases input hyperedge sizes. The {\kq} and {\kkts} consequently return larger hyperedges, reflecting their explicit or implicit cardinality requirements, while {\kt}, {\nbr}, and {\kts} largely follow the changing input distribution. In contrast, {\degk} and {\kd} maintain relatively low average cardinalities because node pruning under strongly induced semantics can remove entire incident hyperedges. Changes in $\xi$ and $D$ have comparatively little effect.

Figure~\ref{fig:eq1_base_avg_cardinality} further shows how different retention mechanisms affect this measure. The {\nbr} remains close to the input because it removes relatively few nodes. For {\kq}, increasing $q$ directly removes small retained hyperedges, whereas {\kkts} has the fixed cardinality floor $|e|\geq k_{in}+2$ from Property~\ref{p9}; with $k_{in}=2$, its average cardinality therefore remains high but nearly constant across $x_1$--$x_4$. The {\kgp} shows a non-monotonic response to $p$: increasing $p$ can trigger additional pruning, while at $x_4$ small hyperedge remnants are removed entirely, leaving relatively larger retained hyperedges.

\spara{Density ratio and average support.}
Figure~\ref{fig:eq1_density_support} reports the density ratio and average support. Increasing $\xi$ raises the density ratios of {\kg}, {\kgp}, and {\ks}, but lowers that of {\kabts}; the average support of {\kabts} increases most clearly. As $\alpha$ increases, {\kg} and {\kgp} become denser, whereas {\ks} shows the opposite trend because smaller hyperedges contribute more strongly to DCS. The density ratio of {\kkts} also decreases, consistent with $\mathcal{S}_{in}(e,u,v)=|e|-2$. Reducing $D$ lowers the density ratio for most models and decreases average support particularly for {\kg}, {\kgp}, and {\ks}.

Under the base configuration (Figure~\ref{fig:eq1_base_density_support}), {\kabts} and the co-occurrence-based core models generally return the highest density ratios, whereas {\nbr} remains close to the input density. The {\kts}, {\kq}, and {\kkts} can instead return density ratios below $1$ because hyperedge removal is not accompanied by a proportional reduction in nodes. Average support more clearly separates pairwise-interaction models: {\kabts} exhibits the highest values, followed by {\kg}, {\kgp}, and {\ks}, while degree-based, basic neighbour-based, and {\kts} outputs remain closer to the input. For {\kabts}, support is measured on its represented subhypergraph, which may also contain pairs outside $P_k$.

\spara{Average degree and average number of neighbours.}
Figure~\ref{fig:eq1_degree_nbr} compares interaction intensity with interaction breadth. As $\xi$ increases, average degree rises for {\kg}, {\kgp}, and {\ks}, while the average number of neighbours generally follows the input trend; {\kabts} is the main exception, decreasing in both measures. Increasing $\alpha$ reduces the average number of neighbours for all models, while average degree increases for {\kg} and {\kgp} but decreases for {\ks}, {\kq}, and {\kkts}. Reducing $D$ lowers both measures, particularly for {\kabts}, {\kgp}, and {\kg}.

Under the base configuration (Figure~\ref{fig:eq1_base_degree_nbr}), {\degk}, {\kd}, {\kg}, and {\ks} show stronger increases in average degree than in the average number of neighbours from $x_1$ to $x_4$, indicating greater concentration of hyperedge participation relative to interaction breadth. The {\kabts} shows the clearest concentration, with increasing average degree and decreasing average number of neighbours. The {\kq} shows the opposite pattern because larger retained hyperedges expose nodes to more distinct co-members through fewer incident hyperedges. The {\kt}, {\kts}, and {\kkts} change little, while the sharp decrease of {\kgp} at $x_4$ should be interpreted together with its very small remaining node set.

\subsubsection{\texorpdfstring{\textbf{EQ2}}{EQ2}. Behaviour on Real-world Hypergraphs}

\begin{figure*}[p]
    \centering
    \includegraphics[width=\linewidth,height=0.955\textheight,keepaspectratio]{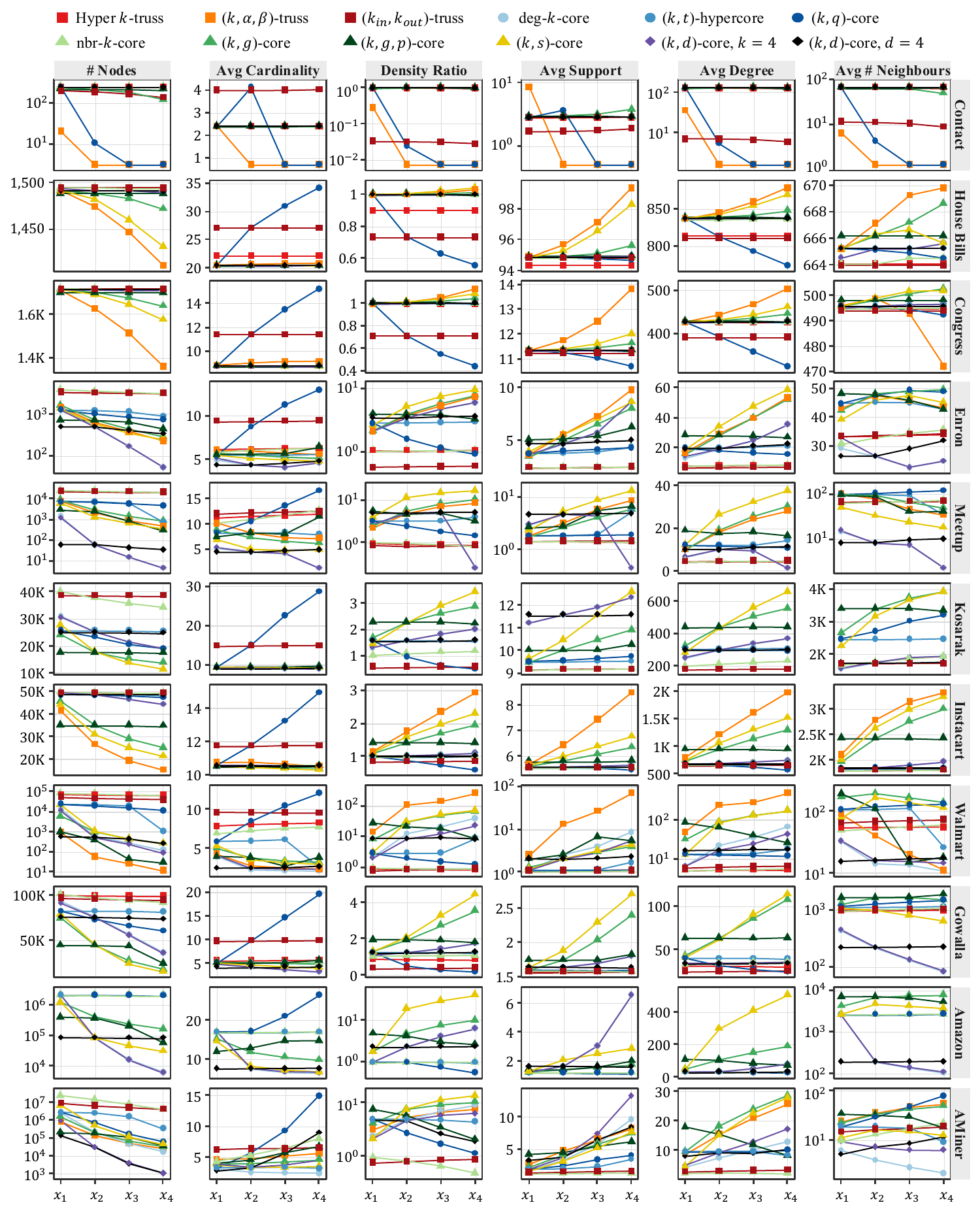}
    \Description{A grid of line plots, one row per real-world dataset and one column per structural measure, showing each model over settings x1 to x4.}
    \caption{Results on the real-world hypergraphs.}
    \label{fig:eq2}
\end{figure*}

Figure~\ref{fig:eq2} reports the same six structural measures as in \textbf{EQ1} on the real-world hypergraphs. Because the datasets differ substantially in size, degree, number of neighbours, hyperedge cardinality, and pairwise support, we focus on how these dataset characteristics affect the behaviour of the models under the common parameter protocol. For large-scale datasets on which a model does not complete within the time or memory limit, the corresponding results are omitted.

\spara{Feasibility.}
All core-based models complete on every dataset, whereas the truss-based models are more affected by their auxiliary structures. The {\kkts} fails only on Amazon, consistent with its large co-occurring-pair space. The {\kabts} exceeds the memory limit on Kosarak, Gowalla, and Amazon, whose large hyperedges increase the cost of its projected structure and node-triple processing. The {\kts} fails on Kosarak, Instacart, Amazon, and AMiner, where large hyperedge sets or overlap structures make hyper-triangle processing expensive. Thus, truss feasibility depends not only on $|V|$ or $|E|$, but also on the co-occurring-pair space, hyperedge cardinalities, and hyperedge overlap.

\spara{Number of nodes.}
Node retention varies substantially across datasets. On House Bills and Congress, most models retain nearly all nodes over the tested ranges, whereas {\kq} on Contact and {\degk} on Meetup change sharply within a single parameter step. More gradual reductions appear on Enron, Meetup, and Walmart. Thus, the same numerical parameter range can produce very different responses across datasets.

The relevant scale depends on the structural quantity being thresholded. In the degree-oriented {\kd} setting, the fixed $k=4$ neighbour constraint has little additional effect on Kosarak, Instacart, Gowalla, and Amazon, so $\mathcal{C}_{4,d}$ remains close to the corresponding deg-$d$-core; the effect is clearer on sparse AMiner. The tested fraction thresholds in {\kt} and {\kgp} are also weak on several large datasets, while {\kg} and {\ks} remain more responsive. Parameter ranges should therefore be selected from the corresponding degree, number of neighbours, hyperedge-cardinality, and pairwise-support distributions of the input.

\spara{Average cardinality.}
Average cardinality remains close to the input for most model--dataset pairs. The {\kq} shows the clearest increases, consistent with its cardinality constraint. As in \textbf{EQ1}, {\degk} and {\kd} can return lower average cardinalities when substantial node pruning occurs under strongly induced semantics, as on Meetup, Walmart, and Amazon. This effect is weaker on Kosarak, Instacart, and Gowalla, where fewer nodes are removed. Thus, average cardinality is governed more by hyperedge-retention semantics and pruning than by node-set size alone.

\spara{Density ratio and average support.}
The density-ratio results largely agree with \textbf{EQ1}. The {\kabts} generally produces the highest values, followed by {\kg} and {\ks}, while {\nbr} often remains close to the input. The {\kts}, {\kkts}, and {\kq} frequently return density ratios below $1$, reflecting their different balance between node and hyperedge retention. Hence, density ratio should be interpreted as an output characteristic rather than a ranking of cohesiveness.

Average support shows stronger dataset dependence. On House Bills, Congress, Kosarak, and Instacart, where pairwise support is already high, most models remain close to the input. On lower-support datasets, {\kabts}, {\kg}, {\kgp}, and {\ks} show clearer increases, whereas degree-based, basic neighbour-based, and {\kts} outputs change less. Thus, the benefit of pairwise-interaction constraints depends strongly on the repeated co-occurrence already in the input.

\spara{Average degree and average number of neighbours.}
The two measures again distinguish hyperedge participation from interaction breadth. On datasets with gradual parameter responses, {\kg}, {\ks}, and {\kabts} increase average degree more strongly than the average number of neighbours, indicating more concentrated participation among the surviving nodes.

Other models show different patterns. The {\nbr} tends to increase the average number of neighbours while keeping average degree closer to the input, whereas {\degk} can increase average degree while reducing the average number of neighbours on sparse datasets. The {\kq} often shows the opposite combination because larger retained hyperedges expose nodes to more distinct co-members through fewer incident hyperedges. These results confirm that degree and number of neighbours capture different forms of connectivity and should be interpreted jointly.

\begin{figure}[t]
    \centering
    \includegraphics[width=\linewidth]{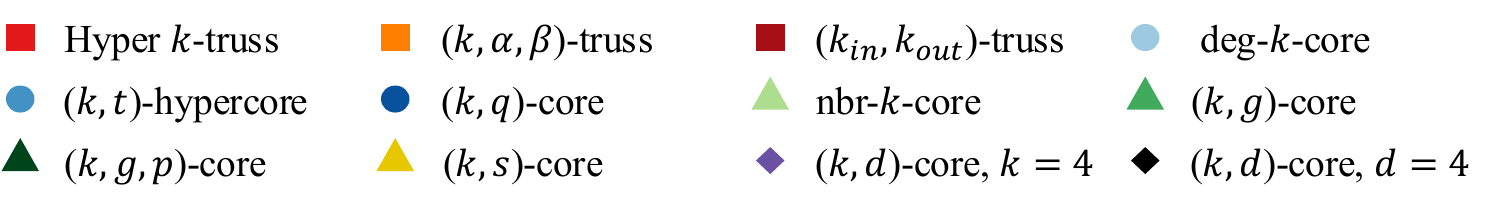}\\[2pt]
    \includegraphics[width=0.8\linewidth]{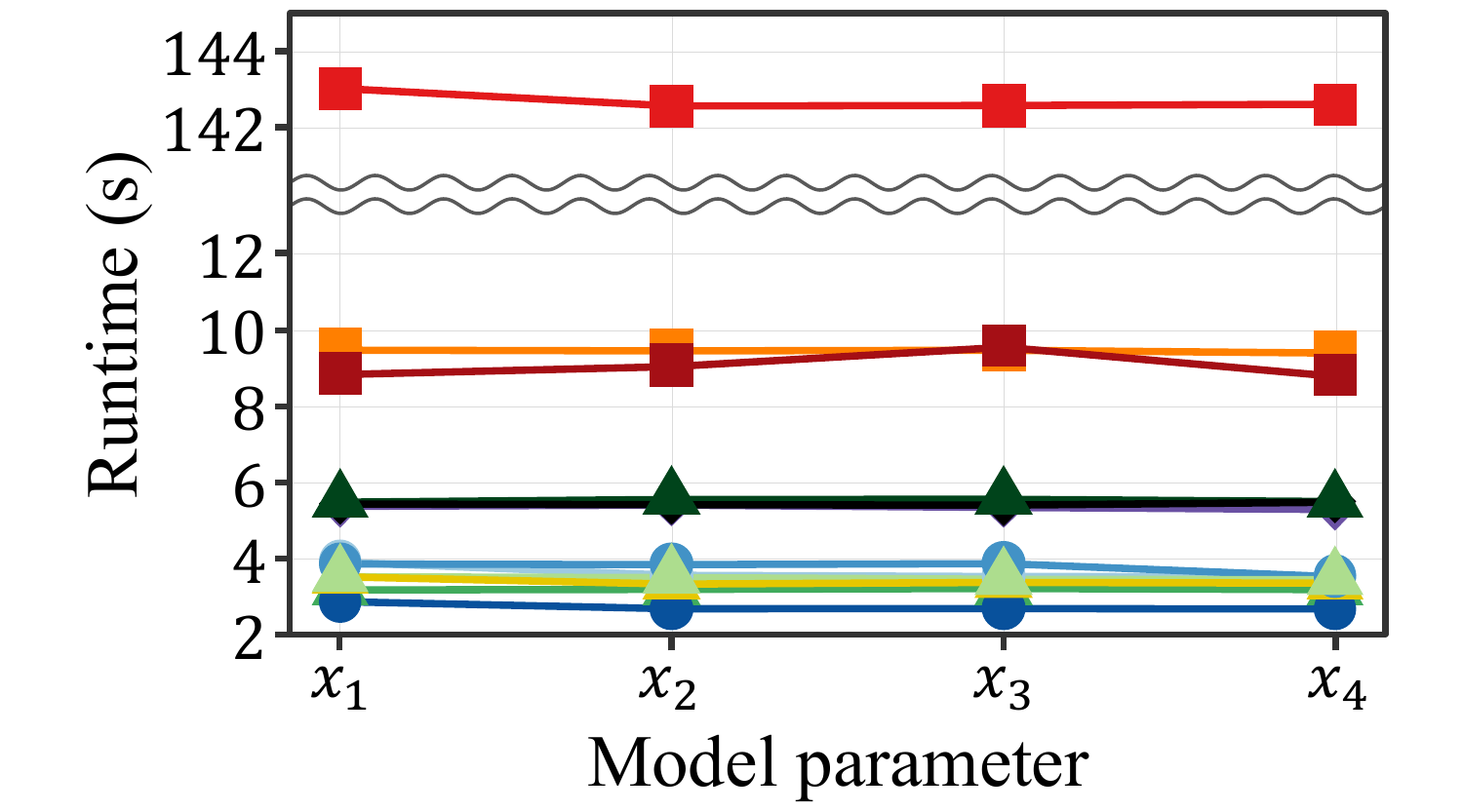}
    \Description{Line plot of the running time of each model under settings x1 to x4.}
    \caption{Running time under the four parameter settings of each model.}
    \label{fig:eq3_parameter_sensitivity}
\end{figure}

\subsubsection{\texorpdfstring{\textbf{EQ3}}{EQ3}. Runtime Sensitivity to Parameter Settings}

Figure~\ref{fig:eq3_parameter_sensitivity} reports the running time of each model on ten instances of the base synthetic configuration ($n=40$k) under the four model-specific settings $x_1$--$x_4$. Since these settings are not matched across models, we focus on within-model runtime variation. For most models, running time changes only modestly across the four settings. This is consistent with their computational structure: computation-based methods spend substantial time constructing auxiliary structures and computing degree, neighbourhood, or support information, while threshold changes mainly affect filtering or peeling. For decomposition-based methods, the cost is largely determined by the decomposition procedure rather than by a single threshold. Consequently, stricter settings do not necessarily increase running time. Compared with the output changes observed in \textbf{EQ1} and \textbf{EQ2}, runtime is less sensitive to the tested parameter ranges for most models.

\begin{figure}[t]
    \centering
    \includegraphics[width=\linewidth]{1_eq4_legend.pdf}\\[2pt]
    \begin{subfigure}[b]{\linewidth}
        \centering
        \includegraphics[width=0.8\linewidth]{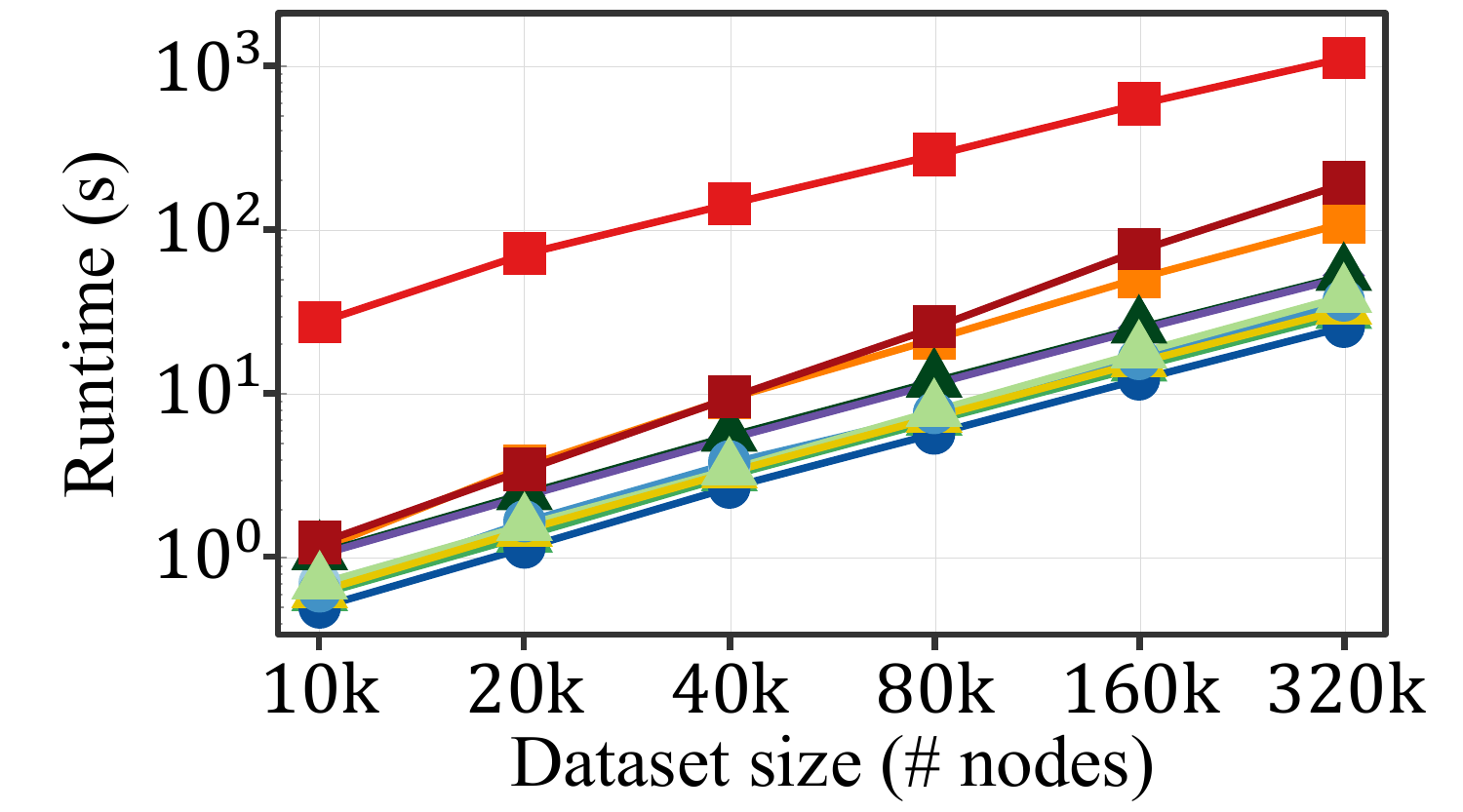}
        \caption{Running time}
        \label{fig:eq4_runtime}
    \end{subfigure}

    \vspace{4pt}
    \begin{subfigure}[b]{\linewidth}
        \centering
        \includegraphics[width=0.8\linewidth]{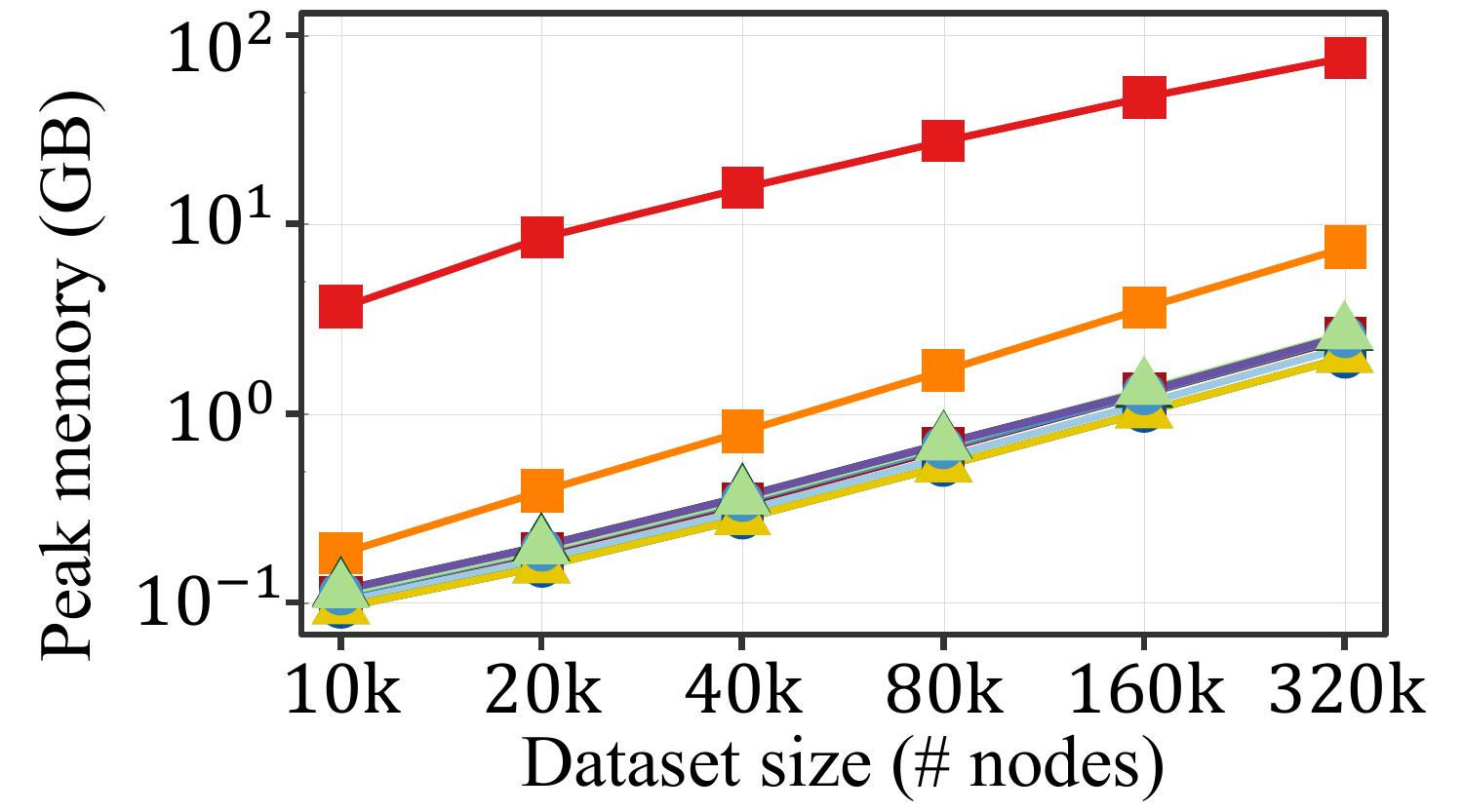}
        \caption{Peak memory}
        \label{fig:eq4_memory}
    \end{subfigure}
    \Description{Two log-scale line plots of running time and peak memory of each model as the number of nodes grows from 10k to 320k.}
    \caption{Scalability with respect to the number of nodes.}
    \label{fig:eq4_scalability}
\end{figure}

\subsubsection{\texorpdfstring{\textbf{EQ4}}{EQ4}. Scaling with Input Size}
Figure~\ref{fig:eq4_scalability} reports the end-to-end running time and peak memory usage as the number of nodes increases from $10$k to $320$k. We use the $x_2$ setting of Table~\ref{tab:param}. For each input size, we generate ten independent instances and report the median. All preprocessing results and decomposition caches are cleared between runs. Since the implementations differ in programming language and optimisation level, we focus on scaling trends rather than absolute cross-model performance.

\spara{Running time.}
The core-based models show similar scaling trends and all complete within one minute at $n=320$k. The truss-based models scale less favourably. Among them, {\kkts} shows the steepest increase, while {\kts} has the highest absolute running time due to its hyper-triangle computation. The {\kabts} is the fastest truss-based model in our implementation, but still grows faster than the core-based models. Overall, the results show a clear scalability gap between the two model families under our experimental setting.

\spara{Memory usage.}
All core-based models show approximately linear growth in peak memory usage. The {\kkts} exhibits a similar trend on these synthetic datasets, while {\kabts} grows more rapidly as its projected structure expands. The {\kts} consistently requires the most memory because it maintains information over overlapping hyperedges and hyper-triangles. Thus, the auxiliary structures of truss-based models can become a major memory bottleneck.

\section{Practical Guidelines}

\begin{table}[t]
\small
\centering
\renewcommand{\arraystretch}{1.25}
\setlength{\tabcolsep}{3pt}
\caption{Practical guidelines for selecting cohesive subgraph models.}
\label{tab:practical_guidelines}
\begin{tabular}{>{\centering\arraybackslash}m{2.0cm}||c|>{\centering\arraybackslash}m{3.35cm}}
\hline
\textbf{Analytical objective}
& \textbf{\begin{tabular}{@{}c@{}}Models to\\ consider\end{tabular}}
& \textbf{Main consideration} \\ \hline \hline

Frequent hyperedge participation
&
\begin{tabular}{@{}c@{}}
{\degk} \\
{\kt} \\
{\kd}
\end{tabular}
&
Do not directly require strong pairwise interaction
\\ \hline

Many distinct neighbours
&
\begin{tabular}{@{}c@{}}
{\nbr} \\
{\kd}
\end{tabular}
&
May be less selective on neighbour-dense data
\\ \hline

Repeated pairwise interactions
&
\begin{tabular}{@{}c@{}}
{\kg} \\
{\kgp} \\
{\ks}
\end{tabular}
&
Requires pairwise interaction computation and threshold selection
\\ \hline

Triangle-supported cohesion
&
{\kabts}
&
High computational and memory cost
\\ \hline

Preference for larger hyperedges
&
\begin{tabular}{@{}c@{}}
{\kq} \\
{\kkts}
\end{tabular}
&
Sensitive to hyperedge cardinality; may yield low density
\\ \hline

Cohesion among overlapping hyperedges
&
{\kts}
&
High computational cost; sensitive to hyperedge overlap
\\ \hline

\end{tabular}
\end{table}

\spara{Computational feasibility.}
Model selection should account for the auxiliary structures materialised by each algorithm, as these structures can substantially affect both running time and memory usage beyond what is suggested by the size of the input hypergraph alone. This consideration is particularly important for truss-based models: the {\kkts} stores support information over distinct co-occurring node pairs, the {\kabts} constructs a projected structure whose size is strongly affected by hyperedge cardinality, and the Hyper $k$-truss maintains information over overlapping hyperedge pairs and their hyper-triangles. Consequently, the number of distinct co-occurring node pairs, the hyperedge-cardinality distribution, and the extent of hyperedge overlap should be considered when assessing the practical feasibility of these truss-based models on large hypergraphs.

\spara{Cohesion objective.}
Model selection should also consider which notion of cohesiveness is most relevant to the analytical objective, since different cohesion signals lead to substantially different output behaviours. Table~\ref{tab:practical_guidelines} summarises practical model-selection guidelines by combining the structural properties encoded by each model with the empirical behaviour observed in our experiments. The table is intended as a qualitative guide rather than a ranking, since the appropriate model also depends on dataset characteristics, subhypergraph semantics, and the parameter regime.

\spara{Dataset-aware parameter selection.}
Parameter values should be chosen with respect to the structural distributions of the input hypergraph rather than applied uniformly across datasets. When the same parameter range is applied across datasets, absolute degree and neighbour thresholds may be too weak on dense hypergraphs but overly restrictive on sparse ones, while fraction-based thresholds may have little effect when most hyperedges retain similar proportions of their nodes. Our experiments also show that the responses of co-occurrence-based models depend on the amount of repeated co-occurrence present in the data. Therefore, the degree, number of neighbours, hyperedge-cardinality, and pairwise-support distributions provide useful references for selecting an appropriate parameter range for a given dataset.

\section{Conclusion}\label{sec:conclusion}

In this paper, we presented a systematic comparative analysis of eight core-based and three truss-based cohesive subgraph models for hypergraphs, integrating structural classification, formal analysis of model relations, and large-scale empirical evaluation. We organised the core-based models by their cohesion signals, established formal relations among them, and evaluated all models under a common setting on synthetic and real-world hypergraphs. Our results show that computational feasibility depends strongly on model-specific auxiliary structures, different models return structurally distinct subhypergraphs because they encode different notions of cohesiveness, and parameter sensitivity varies with dataset characteristics. These findings indicate that model selection should consider not only computational cost, but also the structural property targeted by the analysis and the characteristics of the input hypergraph. In particular, degree, number of neighbours, hyperedge-cardinality, and pairwise-support distributions provide useful references for choosing appropriate models and parameter ranges. Overall, our benchmark provides practical guidance for selecting cohesive subgraph models according to computational constraints and analytical objectives, while clarifying the trade-offs among different notions of hypergraph cohesiveness.

\bibliographystyle{ACM-Reference-Format}
\bibliography{99_ref}

\end{document}